\documentclass[PAPER, atlasdraft=false, cernpreprint, UKenglish, texmf, orcidlogo]{atlasdoc}
\usepackage{graphicx}
\usepackage{tikz}
\usetikzlibrary{shapes.geometric}
\usepackage{multirow}

\newsavebox{\hmumuFlowBox}
\usepackage{atlaspackage}
\usepackage{atlasbiblatex}

\usepackage{atlasphysics}
\graphicspath{{logos/}{figures/}}

\usepackage{ANA-HIGP-2025-20-PAPER-defs}

\AtlasTitle{Measurement of the $H \to \mu^{+} \mu^{-}$ decay in $pp$ collisions with the ATLAS detector}

\AtlasAbstract{A measurement of the decay of the Higgs boson into the dimuon final state is presented using the full $pp$ collision dataset recorded by the ATLAS experiment during Run~3 of the Large Hadron Collider, corresponding to an integrated luminosity of $307 fb^{-1}$ at $\sqrt{s} = 13.6~\,\text{Te\kern -0.1em V}$. To enhance the sensitivity, the results are combined with those from Run~2, which correspond to an integrated luminosity of $140 fb^{-1}$ at $\sqrt{s} = 13~\,\text{Te\kern -0.1em V}$. Combining the two data-sets, an excess of events over the background is observed  with a significance of $4.3 \sigma$ ($3.0 \sigma$ expected in the  Standard Model). The best-fit signal strength, defined as the ratio of the measured cross-section $\sigma(pp \to H \to \mu^{+} \mu^{-})$ to its Standard Model prediction, is $\mu = 1.45 ~^{+0.37} _{-0.35} \xspace$.
This result represents the most precise measurement of this process to date, providing strong evidence for the \(H \to \mu^{+} \mu^{-}\) decay and serving as a direct test of Yukawa couplings to a second-generation fermion.}

\AtlasRefCode{HIGP-2025-20}

\PreprintIdNumber{CERN-EP-2026-325}

\AtlasJournal{ROPP}
\AtlasCoverEgroupAnalysisTeam{atlas-higp-2025-20-analysis-team@cern.ch}

\hypersetup{pdftitle={ATLAS document},pdfauthor={The ATLAS Collaboration}}

\begin{document}

\maketitle

\tableofcontents

\section{Introduction}
\label{sec:intro}

In July 2012, the ATLAS and CMS Collaborations announced the discovery
of a new particle~\cite{HIGG-2012-27, CMS-HIG-12-028} at the CERN Large Hadron
Collider (LHC) with tested properties consistent with the Standard Model (SM)
Higgs boson~\cite{HIGG-2013-17, CMS-HIG-14-018, HIGG-2014-14, HIGG-2015-07}, denoted by~$H$.

One of the key features of the SM is the predicted proportionality between the fermion masses and their interaction strengths with the Higgs boson, the Yukawa interactions. The existence of three distinct fermion generations is due to the differences in the values of their Yukawa couplings and this is the only SM interaction that can distinguish between the generations. It is therefore crucial to experimentally verify this fundamental aspect of the SM.
While the interaction between the Higgs boson and the third-generation charged fermions
has already been observed by both the ATLAS and CMS
Collaborations~\cite{HIGG-2015-07, HIGG-2018-04, HIGG-2018-13, CMS-HIG-18-016, CMS-HIG-17-035} and found to be in agreement to the SM to a precision of about 10\%,
the interactions with fermions of the other generations have yet to be established.
The \hmm\ decay\footnote{Throughout this paper, particles and anti-particles are represented with the same symbol and the charge is omitted.} offers the cleanest opportunity to
measure the Higgs boson interaction with a second-generation fermion at the LHC.
The SM branching ratio of the Higgs boson with $m_H =
125.09\GeV$~\cite{HIGG-2014-14} decaying into a dimuon final state is $(2.17 \pm 0.04) \times 10^{-4}$~\cite{deFlorian:2016spz}.
However, physics beyond the SM could modify the branching ratio~\cite{Abe:2017jqo,Dery:2013rta}.

Both the ATLAS and CMS Collaborations carried out searches for the \hmm\ process.
Their most recent results~\cite{HIGP-2024-11, CMS-HIG-19-006} reported evidence for this process.
The CMS Collaboration reported a signal strength (defined as the measured $pp \to H \to \mu \mu$ cross-section divided by its SM prediction) of $\mu = 1.19 ^{+0.43}_{-0.41}$ based on the Run~2 data set, with an observed (expected) significance of $3.0\sigma$ ($2.5\sigma$) .
The ATLAS Collaboration measured a signal strength  of $\mu = 1.4 \pm 0.4$ with an observed (expected) significance of $3.4\sigma$ ($2.5\sigma$)  obtained by combining the Run~2 results~\cite{HIGG-2019-14} with the partial Run~3 dataset collected during 2022--2024.

This paper presents an improved search for the dimuon decay of the Higgs boson
using \lumirthree of $pp$ collisions at a centre-of-mass energy $\sqrt{s}=13.6$ \TeV,
recorded with the ATLAS detector during the full LHC Run~3 period, spanning the years 2022 to 2026.
The results are then combined with those of the previously published Run~2 analysis~\cite{HIGG-2019-14}.

The analysis selects events with two opposite-charge muons and classifies them into 23 mutually exclusive categories based on the event topology and multivariate (MVA) discriminants to enhance the signal sensitivity. The event categorisation exploits the topological and kinematic differences between the signal production modes and the background processes.
After event categorisation, the signal yield is extracted from a simultaneous fit to the dimuon mass
(\mmm) distributions in the range 110--160\,\GeV\ together with background normalisation and shape parameters, exploiting the resonant behaviour of the Higgs boson signal.
The Higgs boson is assumed to have a mass of $m_H = 125.09\GeV$~\cite{HIGG-2014-14} for all results presented.  More recent measurements of the Higgs boson mass~\cite{HIGG-2019-16,HIGG-2022-20,CMS-HIG-24-007} are compatible with this value within their uncertainties.

Compared to the previous publication~\cite{HIGP-2024-11}, several improvements are  made.
All the categories are optimised to account for the increased data set, photon candidates originating from muon final-state radiation (FSR) are included in the calculation of \(m_{\mu\mu}\) in all categories, the muon coverage is extended in the forward region, and a new approach based on neural networks (NN) is adopted for the categories
targeting various Higgs-boson production processes such as gluon--gluon fusion (\ggF), vector-boson fusion (VBF) processes and
associated production with a vector boson ($VH$).
These improvements increase the expected sensitivity by approximately 6\% when evaluated using the same dataset size of~\cite{HIGP-2024-11}. Together with the increased luminosity, the analysis sensitivity is improved by 39\% relative to the previous analysis.

%
%

%
%

%
%
%
%
%
%

%
%
%
%
%
%


%
\section{ATLAS detector}
%

%
\label{sec:detector}
The ATLAS experiment~\cite{PERF-2007-01,GENR-2019-02} at the LHC is a multipurpose particle detector
with a forward--backward symmetric cylindrical geometry and a near \(4\pi\) coverage in
solid angle.\footnote{\AtlasCoordFootnote}
It consists of an inner tracking detector (ID) surrounded by a thin superconducting solenoid
providing a \qty{2}{\tesla} axial magnetic field, electromagnetic and hadronic calorimeters, and a muon spectrometer.
The inner tracking detector covers the pseudorapidity range \(|\eta| < 2.5\).
It consists of silicon pixel, silicon microstrip, and transition radiation tracking detectors.
Lead/liquid-argon (LAr) sampling calorimeters provide electromagnetic (EM) energy measurements
with high granularity within the region \(|\eta|< 3.2\).
A steel/scintillator-tile hadronic calorimeter covers the central pseudorapidity range (\(|\eta| < 1.7\)).
The endcap and forward regions are instrumented with LAr calorimeters
for EM and hadronic energy measurements up to \(|\eta| = 4.9\).
The muon spectrometer (MS) surrounds the calorimeters and is based on
three large superconducting air-core toroidal magnets with eight coils each.
The field integral of the toroids ranges between \num{2.0} and \qty{6.0}{\tesla\metre}
across most of the detector.
The MS includes a system of precision tracking chambers up to \(|\eta| = 2.7\) and fast detectors for triggering up to \(|\eta| = 2.4\).
The luminosity is measured mainly by the LUCID--2 detector, which is located close to the beampipe.
A two-level trigger system was used to select events~\cite{TRIG-2022-01}.
The first-level trigger is implemented in hardware and used a subset of the detector information
to accept events at a rate close to \qty{100}{\kHz}.
This is followed by a software-based trigger that
reduced the accepted rate of complete events to \qty{3}{\kHz} on average,
depending on the data-taking conditions.
A software suite~\cite{SOFT-2022-02} is used in data simulation, in the reconstruction
and analysis of real and simulated data, in detector operations, and in the trigger and data acquisition
systems of the experiment.


%
\section{Data and simulated event samples}
%

\label{sec:samples}
The $pp$ collision data at $\sqrt{s} =13.6~\tev{}$ analysed correspond to the full Run~3 dataset, with an integrated luminosity of \lumirthree  after application of data quality requirements~\cite{DAPR-2018-01}.
The fraction of recorded events that passes the good-quality requirement in Run~3 is 92\%.
The mean number of interactions per bunch crossing was about 56.
The events used in this analysis were collected  with  triggers~\cite{TRIG-2022-01} that require at least one isolated muon with \pT$>$ 24 \GeV, or \pT$>$ 50 \GeV\ without isolation requirements.  The trigger efficiency  for the sum of the signal processes is about 91\%\ relative to the common event preselection described in Section \ref{sec:selection}.

Signal samples were generated for the main Higgs boson production modes, assuming $\mhiggs=\samplesmh$ and $\gammahiggs=\samplesgh$~\cite{Heinemeyer:2013tqa}, with the \POWHEG~\cite{Nason:2004rx,Frixione:2007vw,Alioli:2010xd,Campbell:2012am,Hamilton:2012np,Hamilton:2012rf,Hamilton:2013fea,Hamilton:2015nsa} program and the \PDFforLHC[21] parton distribution function (PDF) set~\cite{Ball:2022oua}. The parton-level events were subsequently passed to \PYTHIA[8]~\cite{Sjostrand:2014zea}, which was used to simulate Higgs boson decays, parton showering, final-state QED photon radiation, hadronisation, and the underlying event, employing the A14 parameter tune~\cite{ATL-PHYS-PUB-2014-021}. The samples are normalised to the  theoretical predictions of the SM production cross-sections, as reported in Ref.~\cite{deFlorian:2016spz}. This normalisation factor also accounts for the \hmm branching ratio, evaluated with HDECAY~\cite{Djouadi:1997yw,Spira:1997dg,Djouadi:2006bz,Djouadi_2019} and PROPHECY4F~\cite{Bredenstein:2006ha,Bredenstein:2006rh,Bredenstein:2006nk}.

Higgs boson production through gluon--gluon fusion (\ggF) was simulated with next-to-next-to-leading-order (NNLO) accuracy in perturbative quantum chromo-dynamics (QCD) for inclusive observables using the NNLOPS prescription~\cite{Hamilton:2013fea}, followed by a reweighting of the Higgs boson rapidity distribution~\cite{Catani:2007vq}. The corresponding sample normalisation employs a next-to-NNLO QCD calculation that incorporates next-to-leading-order (NLO) electroweak corrections~\cite{Aglietti:2004nj,Actis:2008ug,Actis:2008ts,Anastasiou:2008tj,Pak:2009dg,Harlander:2009bw,Harlander:2009mq,Harlander:2009my,Actis:2008ug,Anastasiou:2015ema,Anastasiou:2016cez,Dulat:2018rbf,Bonetti:2018ukf}.

Samples describing Higgs boson production through vector-boson fusion (VBF) were simulated at NLO accuracy~\cite{Nason:2009ai,Alioli:2010xd,Nason:2004rx,Frixione:2007vw,Cullen:2011ac,Luisoni:2013cuh} in QCD, while for the Higgs boson production in association with a vector boson ($VH$) the computation was carried out using the \MINLO~\cite{Luisoni:2013cuh} prescription,
which achieves NLO accuracy for $VH$ and $VH$ plus one-jet production.
The loop-induced \(gg\to ZH\) process was generated separately at leading order with \POWHEGBOX.
The VBF samples are normalised to an approximate-NNLO QCD cross-section including NLO electroweak corrections~\cite{Ciccolini:2007jr,Ciccolini:2007ec,Bolzoni:2010xr}. The $VH$ samples are instead normalised using NNLO QCD cross-sections with NLO electroweak corrections for $q\bar{q}/qg \to VH$, while the $gg \to ZH$ process is normalised to a prediction at NLO plus next-to-leading-logarithm accuracy in QCD~\cite{Ciccolini:2003jy,Brein:2003wg,Brein:2011vx,Altenkamp:2012sx,Denner:2014cla,Brein:2012ne,Harlander:2014wda,Harlander:2018yio}.

Higgs boson production in association with a top-quark pair, \ttH, was simulated at NLO QCD accuracy. Its normalisation is obtained from a cross-section calculation at NLO in QCD that also includes NLO electroweak corrections~\cite{Beenakker:2002nc,Dawson:2003zu,Yu:2014cka,Frixione:2015zaa}.

Production of the Higgs boson in association with a bottom-quark pair, \bbH, is simulated at NLO QCD accuracy in the four-flavour scheme. The corresponding normalisation is derived from a cross-section calculated at NNLO in the five-flavour scheme and NLO in QCD in the four-flavour scheme, with NLO electroweak corrections included~\cite{karlberg2024adinterimrecommendationshiggs}.

The Drell--Yan (DY) $Z/\gamma^* \to\mu\mu$ background was simulated using \SHERPA[2.2.14]~\cite{Bothmann:2019yzt}. The Drell--Yan samples use NLO matrix elements for configurations with up to two partons and LO  matrix elements for up to five partons. These matrix elements are obtained with the \textsc{Comix}~\cite{Gleisberg:2008fv} and \OPENLOOPS~\cite{Cascioli:2011va,Denner:2016kdg} libraries and the NNPDF3.0 NNLO PDF set~\cite{Ball:2014uwa}. The generated events are matched to the \SHERPA parton shower~\cite{Schumann:2007mg} according to the MEPS@NLO prescription~\cite{Hoeche:2011fd,Hoeche:2012yf,Catani:2001cc,Hoeche:2009rj}.

Diboson ($WW$, $WZ$, and $ZZ$) and electroweak $Zjj$ production were simulated with \SHERPA[2.2.14] and \SHERPA[2.2.16], respectively, using a setup similar to that employed for the Drell--Yan samples.
For the diboson samples, the matrix elements are NLO-accurate for final states containing up to one parton and LO-accurate for up to three partons except for the $Zjj$ sample that is LO for up to one extra parton.

The production of $t\bar{t}$, single-top-quark and  top-quarks in association  with a vector-boson  were generated with \POWHEGBOX~\cite{Frixione:2007nw,Re:2010bp} at NLO accuracy using the NNPDF3.0NLO PDF set. They were subsequently interfaced with \PYTHIA[8] for parton showering and hadronisation, using the A14 parameter tune together with the NNPDF2.3LO PDF set.

The effects of multiple $pp$ collisions occurring in the same or neighbouring bunch crossings (pile-up) are included in the Monte Carlo (MC) simulation by overlaying inelastic $pp$ interactions generated
using a mix of EPOS 2.0.1.4~\cite{Werner:2005jf} with the EPOS LHC
tune~\cite{Pierog:2013ria} and Pythia 8.308~\cite{Bierlich:2022pfr}
with the A3 tune~\cite{ATL-PHYS-PUB-2016-017} and the \NNPDF[2.3lo] PDF
set~\cite{Ball:2012cx}.
The simulated events are reweighted so that the distribution of the average number of interactions per bunch crossing agrees with that measured in data.

Corrections are applied to the simulated events to account for differences in the momentum scales and resolutions, as well as the trigger, reconstruction, identification, and isolation efficiencies measured in data for all physics objects used in this analysis.


%
\section{Object definitions and event reconstruction and selection}
%

\label{sec:selection}
The physics objects required to reconstruct the final states under investigation include the muons produced in the \hmm decay, together with other particles or objects associated with the Higgs boson candidate,
including additional muons, electrons, photons, jets, and missing transverse momentum, \ptmiss, from undetected particles such as neutrinos.

Candidate events are required to contain at least one vertex~\cite{SOFT-2022-02} reconstructed from at least two ID tracks~\cite{IDTR-2021-01}. Among all reconstructed vertices in an event, the primary interaction vertex is defined as the one  with the largest sum of squared transverse momenta of its associated tracks.

Most muon candidates are reconstructed by combining a track measured in the ID with a track recorded in the MS. To enhance muon reconstruction efficiency in the region \(|\eta|<0.1\), where the MS coverage is limited, additional muon candidates are identified by matching a reconstructed ID track with either an MS track segment or a calorimeter energy deposit compatible with a minimum-ionising particle. In the region \(2.5<|\eta|<2.7\), which lies outside the ID coverage, additional muons are reconstructed using an MS track supplemented by forward ID hits whenever possible.
Muon candidates are required to satisfy the loose identification criteria defined in Ref.~\cite{MUON-2018-03}, with $\pT>5\GeV$ and pseudorapidity $|\eta|<2.7$.
The transverse ($d_0$) and longitudinal ($z_0$) impact parameters are defined at the point of closest approach of the muon track to the beamline~\cite{IDTR-2022-04}. The former is measured relative to the beamline axis, while the latter is measured relative to the longitudinal position of the reconstructed primary vertex. When available, the ID-track associated with a muon candidate is required to satisfy the following criteria to ensure compatibility with the primary vertex:  $|z_0 \sin(\theta)|<0.5$~mm  and $|d_0|/\sigma(d_0) < 3$  where $\theta$ is the polar angle of the track and $\sigma(d_0)$ is the uncertainty in the transverse impact parameter, which is calculated with respect to the measured beamline position.
Particle-flow-based isolation criteria~\cite{MUON-2018-03} are imposed to reduce contributions from muons originating from hadron decays.
An improved estimate of \mmm can be obtained by fitting the Higgs boson decay vertex.
The decay vertex is obtained using a least-squares fit that minimises a set of estimators associated with the muon tracks (track $\theta$ and $\phi$, and the charge-to-momentum ratio, $q/p$) and the vertex parameters ($x,y,z$ position) relative to their measured values. The fit accounts for the corresponding covariances and includes a constraint ensuring that the fitted decay vertex remains within the beamspot envelope. This procedure leads to
an improvement in the \mmm resolution of nearly 2\%. The methodology was developed using signal \ggF and VBF and background Drell--Yan MC samples, and was validated with data from the \Zboson-boson resonance peak.

Muons from the \hmm decay may lose part of their energy through QED final-state radiation, affecting both the shape and the peak position of the \mmm distribution~\cite{ATLAS:2012cpa}. Photon candidates~\cite{EGAM-2021-01,EGAM-2021-02} close to muons
($\Delta R(\gamma, \mu)<0.2$) are included in the reconstruction of the Higgs boson invariant mass.
To suppress background from
pile-up interactions, which typically have low transverse energy and are approximately uniformly distributed in $\Delta R$, a requirement  on the transverse energy \et of the photon $ E_{\mathrm{T}}(\gamma) > 25 \GeV \times \Delta R(\gamma, \mu) + 3 \GeV $  is imposed.
Photon candidates from FSR are found in about 7\% of the simulated signal events, and the recovery improves the root-mean-square  of the reconstructed mass distribution by approximately 4\%.

Electron candidates must satisfy the medium likelihood-based identification criteria defined in~\cite{EGAM-2021-01,EGAM-2021-02}, and have $\pT>7\GeV$ and $|\eta| <2.47$. They must be isolated from additional nearby inner-detector tracks and energy deposits in the calorimeters~\cite{EGAM-2019-01}. Electrons must satisfy $|z_0 \sin(\theta)|<0.5$~mm and $|d_0|/\sigma(d_0) < 5$.

Jets are reconstructed from particle-flow objects~\cite{PERF-2015-09} with the anti-$k_t$ algorithm~\cite{Cacciari:2008gp,Fastjet}, using a radius parameter of $R=0.4$. To reduce the impact of pile-up, dedicated jet-vertex-tagging~\cite{PERF-2014-03,ATL-PHYS-PUB-2019-026} requirements are imposed separately on central and forward jets. Jets containing $b$-hadrons are identified using the transformer-based GN2 neural-network tagger~\cite{FTAG-2023-05} operating at an 85\% $b$-tagging efficiency working point.
The missing transverse energy  \etmiss of the event is defined as the magnitude of the transverse momentum \ptmiss, which is the negative vector sum of the  selected and calibrated physics objects, together with other inner-detector tracks originating from the primary vertex that are not associated with any of these objects~\cite{JETM-2020-03}.

\begin{table}[tbh]
\begin{center}
\caption{Event selection criteria and requirements on leptons, $b$-tagged jets, and \etmiss for the categories targeting Higgs boson production processes.}
\label{tab:evtsel}
\small
\begin{tabular}{lc}
\toprule
& Selection \\
\midrule
& Primary vertex\\
Common preselection & Two opposite-sign (OS) muons\\
& Muons: $|\eta| < 2.7$, $\pT^\mathrm{lead} > 27\GeV$, $\pT^\mathrm{sublead} > 15\GeV$\\
\midrule
Fit region & $\mmm = 110- 160~\GeV$\\
\midrule
\multirow{2}{*}{Jets}            & $\pT > 25\GeV$ and $|\eta|<2.5$\\
& or $\pT > 30\GeV$ and $2.5 < |\eta|< 4.5$ \\
\midrule
\multirow{2}{*}{$b$-tagged jets} & $\pT > 20\GeV$ and $|\eta|<2.5$\\
&  Tagging efficiency working point of 85\% \\
\midrule
ttH categories & At least one $b$-tagged jet \\
VH4L category & Exactly two additional $e$ or $\mu$ with $\pT > 8\GeV, 5\GeV$ ($\mu$) / $7\GeV$ ($e$), no $b$-tagged jets \\
VH3L categories & Exactly one additional $e$ or $\mu$ with $\pT > 15\GeV$, no $b$-tagged jets \\
VH2L categories & No additional lepton, no $b$-tagged jets, $\etmiss > 120~\GeV$\\
VBF and \ggF categories & No additional lepton, no $b$-tagged jets, $\etmiss < 120~\GeV$\ \\
\bottomrule
\end{tabular}
\end{center}
\end{table}

Events are selected by requiring at least two muon candidates with opposite electric charge.
The leading muon must satisfy $\pT>27\GeV$, ensuring a high trigger efficiency, while the subleading muon is required to have $\pT>15\GeV$.
Depending on the Higgs boson production mechanism being targeted (\ttH, $VH$, or \ggF+VBF), additional requirements are imposed on the presence or veto of further muons, electrons, and $b$-tagged jets, as described in Section~\ref{sec:categorisation}.
A summary of the main event selection criteria is given in Table~\ref{tab:evtsel}. The final signal-plus-background fits are carried out in the mass range $\mmm = 110$--$160\GeV$, from which $3876440$ events are selected in the data.
In the $\mmm = 120$--$130\GeV$ interval, which encompasses approximately $87\%$ of the signal, about 1887 \hmm events are expected.
In this mass window, the overall product of the efficiency and acceptance is approximately $48\%$ relative to all \hmm events expected to be produced through the \ggF, VBF, $VH$ and \ttH processes.

\begin{figure}[!htbp]
\centering
\subfloat[ ]{\includegraphics[width=0.48\textwidth]{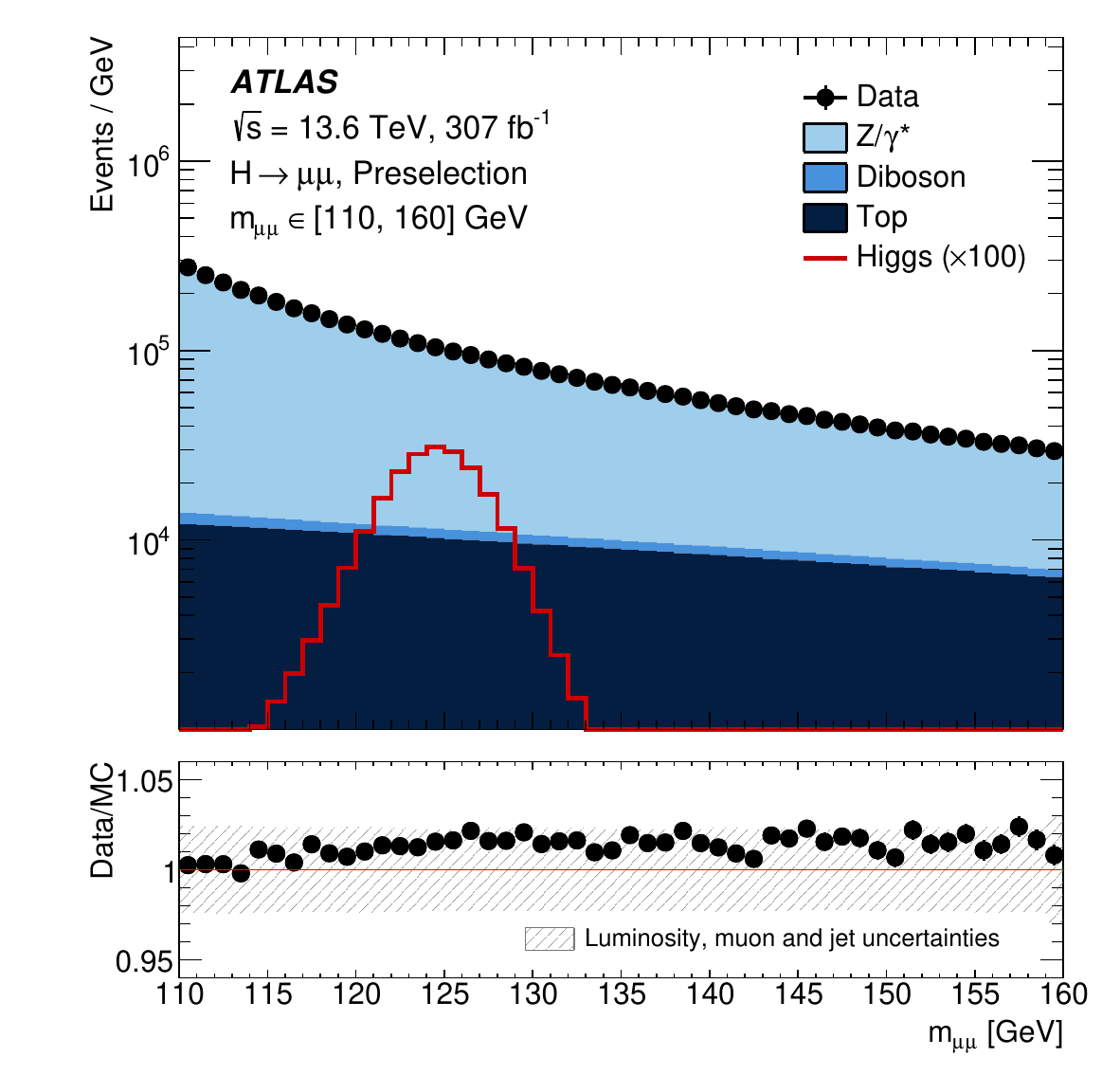}}
\subfloat[ ]{\includegraphics[width=0.48\textwidth]{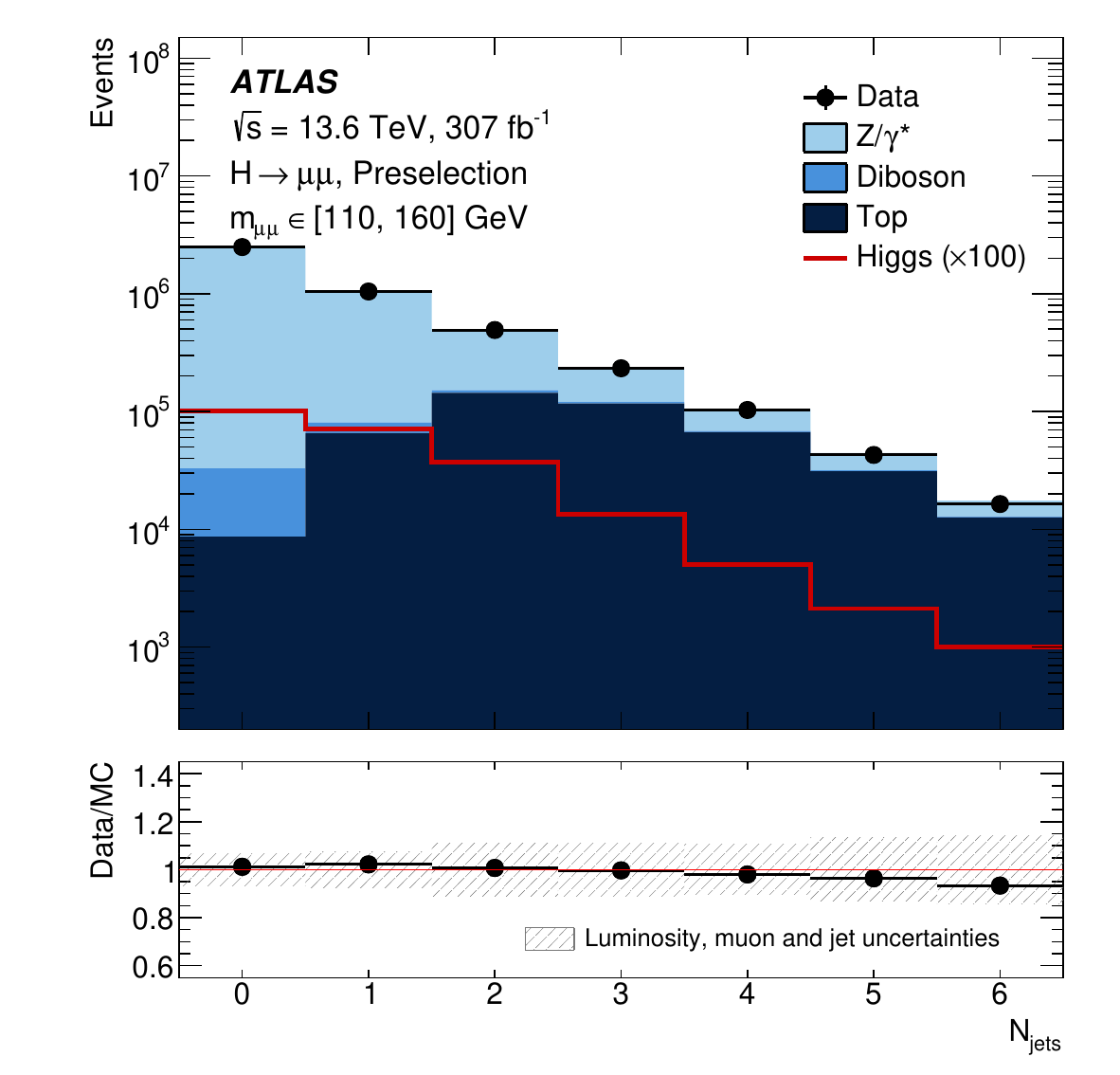}}\\
\caption{Distributions of the (a) dimuon invariant mass and (b) jet multiplicity in the 110--160 \GeV\ mass region for data and simulated samples after applying the selection described in the text.  The SM signal multiplied by a factor 100 is also shown. For some of the data points, the size of the symbol used in the plot is larger than the statistical uncertainty. The uncertainty band on the simulation includes the luminosity, muon and jet uncertainties as explained in Section~\ref{sec:systematics}.}
\label{fig:exp}
\end{figure}

The distributions of the dimuon invariant mass and of the number of jets in the 110-160 \GeV\ mass range for the data and simulated event samples after applying the event selection described above are shown in Figure~\ref{fig:exp}.

%
\section{Event categorisation}
%

\label{sec:categorisation}
The categorisation strategy closely follows that of the previous publication~\cite{HIGP-2024-11}. A brief overview of the basic strategy as well as the description of the improvements introduced in this analysis is provided below.

Events satisfying the preselection criteria of Section~\ref{sec:selection} are classified into 23 mutually exclusive categories.
They are defined to exploit the topological and kinematic differences between the background processes and the different
Higgs boson production modes: \ggF, VBF, $VH$ and \ttH.
The background is dominated inclusively by the DY process, while diboson production, $t \bar{t}$ and single-top production and rarer SM processes such as \ttV production play a significant role in the categories targeting $VH$ and \ttH production.

The events are first assigned exclusively to categories targeting the different Higgs boson production modes, following the order in which they are presented in this paper: ttH, VH4L, VH3L, VH2L, ggF and VBF. If at least one $b$-tagged jet is present, the events are assigned to the ttH categories. The VH4L and VH3L categories require no $b$-tagged jets and at least two or one additional lepton, respectively. The VH2L categories select events with no $b$-tagged jets, no additional leptons and a missing transverse energy above 120 \GeV.
The remaining events (no $b$-tagged jets, no additional leptons and missing transverse energy $<120$ \GeV) are then classified into the 0-jet, 1-jet and $\ge 2$-jet categories according to jet multiplicity. They are enriched in \ggF and VBF signal processes. The selection criteria used to define the different categories are summarised in Table~\ref{tab:evtsel}.

In each of these categories, different multivariate approaches are then used to further classify the events, improving the signal sensitivity as detailed in the following sub-sections.
The MVA categorisation procedures share several features. The modelling of all the input variables used in the MVA training is checked using the events in the side bands of the invariant mass distribution of the data
(\mmm in the ranges 110--120 and 130--160 \GeV). The thresholds applied to the MVA output scores to define the final subcategories are optimised by maximising the expected counting significance in the signal mass window (\mmm in 120--130 \GeV).
To prevent the MVA learning about the signal mass shape, and thereby sculpting the \mmm distribution, all variables based on the muon transverse momenta, as well as those that could be used to infer the signal mass, are divided by the dimuon invariant mass. The only exception is the ttH classification, where the NN includes a specific distance correlation term to reduce correlation between the discriminant score and the mass.
When defining the category boundaries, at least five expected background events, derived from simulation after normalisation to the data side-bands, in the signal mass window are required.

For all categories the MVA training is performed on simulated events with a four-fold approach based on the event number (with the exception of the VH4L category characterised by a very small sample size). In each fold, two subsets are used for training, one subset is used for validation and the remaining subset is used for testing. The training, validation and test assignments are rotated across the four folds so that every simulated event receives a score from a model for which it was not used in the training or validation step. Samples that are not used for training, including data, are divided into the same four event-number subsets and are evaluated by the corresponding fold model. Only these test-set scores are used for the category optimisation.

\begin{figure}[htbp]
\centering
\includegraphics[width=0.68\textwidth]{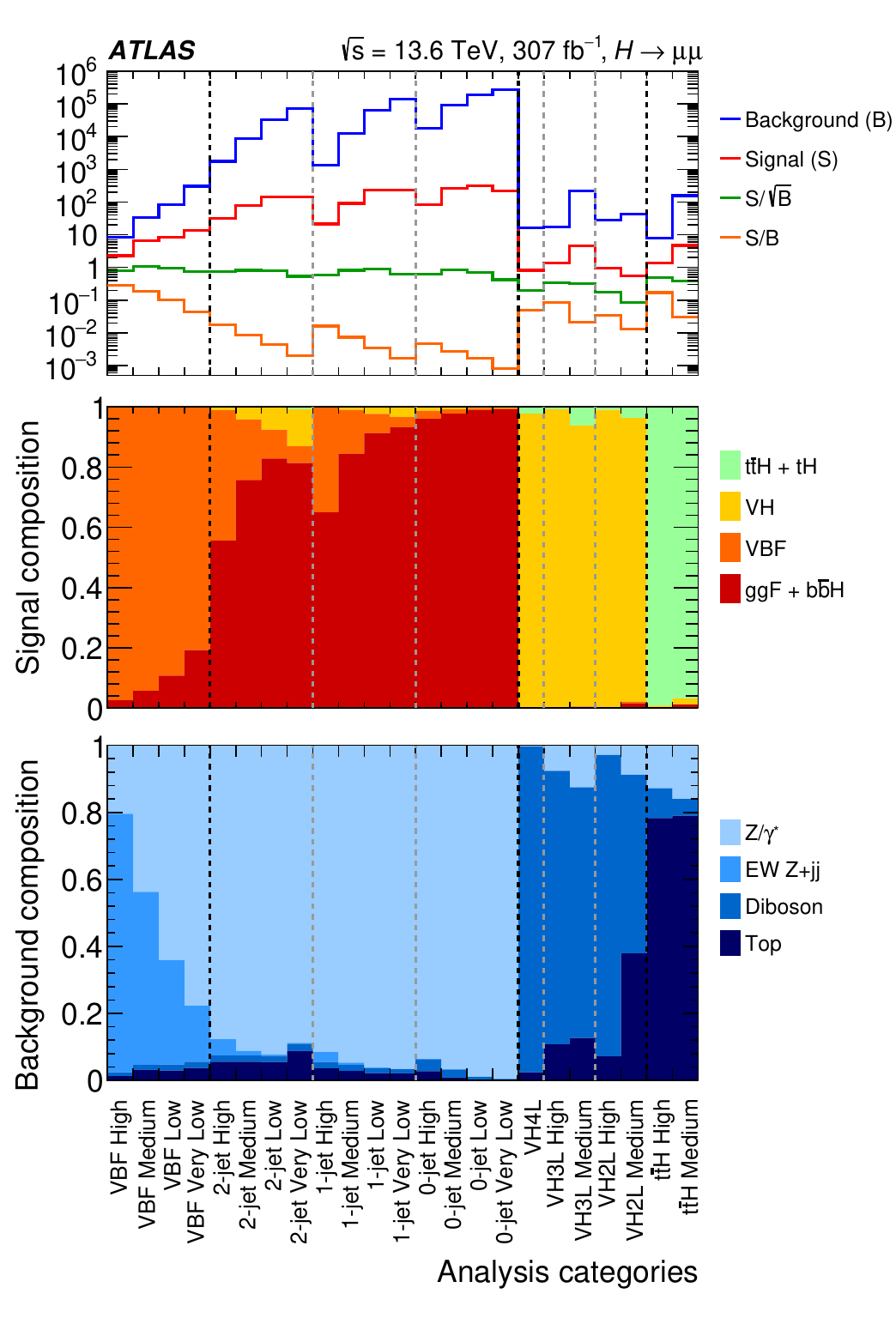}
\caption{Summary of expected signal (S) and background (B) yields, S/B and $\mathrm{S}/\sqrt{\mathrm{B}}$ (top), as well as the signal (middle) and background (bottom) compositions in terms of production modes, in the signal region mass window (120--130 \GeV) for the 23 event categories described in the text. The backgrounds yields are normalised to the data side-bands.}
\label{fig:category:summary}
\end{figure}

A summary of the expected signal and background yields and compositions for the 23 categories described in the following is given in Figure~\ref{fig:category:summary}. The compositions are taken from the full mass range (110--160 \GeV) while the number of events is from the signal mass window (120--130 \GeV).

\subsection{The ttH categories}
These categories target \ttH signal events regardless of the top-quark decay modes.
At first, the presence of at least one $b$-tagged jet based on the GN2 flavour tagging algorithm~\cite{FTAG-2023-05}, with the 85\% efficiency WP is required.
For events in which one of the $W$-boson decays into a muon and a neutrino, a dedicated selection is needed to properly assign the two muons to the Higgs boson decay and correctly reconstruct the \mmm invariant mass used in the final analysis fit.
The third muon is required to have a transverse momentum larger than 15 \GeV, and the invariant mass of all opposite-charge muon pairs is required to be outside the range 84--98 \GeV\
to reduce the contamination from $Z$-boson decays. A $\chi^2$ is constructed using the three muons and the estimated neutrino momentum obtained from the missing transverse momentum, assumed to be equal to the neutrino transverse momentum, and using the information that the neutrino and the muon are produced by an on-shell $W$-boson decay to constrain its longitudinal component~\footnote{If the neutrino longitudinal momentum has no positive solution, the missing transverse energy is increased in steps of 100 \MeV\ until one is found}:
\begin{equation}
\chi^{2} = \Bigg(\frac{m_{\mu\mu} - m_{H}}{\sigma_{H}}\Bigg)^2 + \Bigg(\frac{m_{\mu\nu} - m_{W}}{\sigma_{W}}\Bigg)^2
\end{equation}
where $m_{\mu\nu}$ is the invariant mass of the $W$-boson candidate constructed with the muon and neutrino momenta and $m_{\mu\mu}$ is the invariant mass of the dimuon pair.
The parameters $\sigma_{W}$ and $\sigma_{H}$ are the estimates of the experimental resolutions on the reconstructed Higgs boson and $W$-boson masses obtained from simulation.
Of the two possible combinations for the opposite-charge muon pairs, the one with the lowest $\chi^2$ is chosen as the Higgs boson candidate. This procedure provides the correct muon pair assignment in about 95\% of the \ttH events with a $W \to \mu \nu$ decay.

A NN is then trained to further increase the analysis sensitivity. The NN is developed with the \textsc{Keras} API \cite{chollet2015keras} of \textsc{TensorFlow} \cite{abadi2016tensorflowlargescalemachinelearning}. The NN has a two-term loss function that includes a term for Distance Correlation (DisCo)~\cite{Kasieczka_2020}, which ensures that the NN score remains uncorrelated with the dimuon invariant mass.
The signal sample used for the training comprises \ttH and \tH  events, while the SM background sample includes top-quark production (\ttbar also including associated production with a vector boson and single-top), diboson ($W^{+}W^{-}$, $WZ$, and $ZZ$), and Drell-Yan (DY) processes.  The NN uses 28 input variables describing the kinematics of leptons, missing transverse momentum, jets, and $b$-tagged jets, as well as event-level observables. Two mutually exclusive categories, ttH-Medium and ttH-High, are defined by applying a selection on the NN output. The boundaries of the selection are defined by maximising the expected counting significance in the \mmm range of 120--130 \GeV. The simulated background is rescaled using the number of events in the data mass side-bands.
The kinematic variables used in the NN are summarised in Table~\ref{tab:ttHvariables} of the Appendix.

\subsection{The VH4L/3L categories}
Events that do not pass the ttH selection are then classified depending on the presence of additional leptons (e or $\mu$), targeting $VH$ production with the leptonic decay of the vector boson.
The VH4L category targets $ZH$ events and requires, in addition to the muon pair that passed the selection described in Section~\ref{sec:selection}, at least two same-flavour opposite-sign leptons with transverse momenta above 8 and 5\GeV ($\mu$) / 7 \GeV ($e$) respectively.
For events containing four muons, the opposite-sign pair with the invariant mass closer to that of the $Z$ boson is selected as the $Z$-boson candidate, giving the correct muon pair assignment in 98\%\ of the events.
A boosted decision tree (BDT) algorithm~\cite{Roe:2004na} from the TMVA toolkit is trained using the kinematic properties of the four leptons, including the pair assignment described above, to select a sub-set of events with larger signal-to-background ratio.
The BDT training aims to disentangle the signal $ZH\rightarrow \ell^{+}\ell^{-} \mu^{+}\mu^{-}$ from the main background that is composed of the diboson $ZZ\rightarrow \ell^{+}\ell^{-} \mu^{+}\mu^{-}$ process. %
A requirement on the BDT score is applied to select the VH4L category used in the final fit.  The 15 BDT input variables used in the VH4L categories are summarised in Table~\ref{tab:VH4Lvariables} of the Appendix.

The VH3L category targets mainly the $WH$ production and requires exactly one additional lepton with transverse momentum above 15 \GeV.
For events containing three muons, it is necessary to define a procedure to select one of the two opposite-sign muon pairs as Higgs boson candidate. A $Z$-veto selection is first applied rejecting events with any opposite-sign muon pair with an invariant mass in the range 80--105 \GeV. Similarly to what is done for ttH, a $\chi^2$ is built with the invariant mass of the opposite-sign muons and the transverse mass of the remaining muon and the missing transverse momentum. The combination yielding the smallest $\chi^2$ value is selected as the muon pair assigned to the Higgs boson candidate.
For the VH3L category, an  extreme gradient boosting (XGBoost) BDT~\cite{Chen:2016btl}
is trained to increase the signal-to-background separation using 12 input features based on the kinematics of the leptons, the jets, the missing transverse energy and other event level variables built with the kinematics of these physics objects. In the training, the $WH$ process is treated as  signal, while the other SM processes such as dibosons, top-quark production and DY events are treated as backgrounds. Two mutually exclusive categories, VH3L-Medium and VH3L-High, are defined by applying selection on the BDT score, the High category having the higher signal purity.
The BDT input variables used in the VH3L categories are summarised in Table~\ref{tab:VH3Lvariables} of the Appendix.

\subsection{The VH2L categories}
This category mainly targets $ZH$ with $Z \to \nu \bar{\nu}$ with additional contributions from the $WH$ process with $W \to \ell \nu$ when the lepton is not detected.
To enhance the sensitivity a deep neural network (DNN) is trained using $ZH \to \nu \bar{\nu} \mu^{+} \mu^{-}$ as a signal and other SM processes such as diboson, top quark production and DY events as backgrounds. The 13 input variables are based on the kinematics of the muons, missing transverse momentum and jets. The missing transverse energy significance, defined as the missing transverse energy normalised to its expected uncertainty, is also exploited. This variable is more resilient to pile-up effects than the missing transverse momentum. To avoid the DNN learning about the signal mass, the training is restricted to the dimuon mass in the range 116---133 \GeV, and the kinematic variables are normalised to \mmm. Two categories, VH2L-Medium and VH2L-High, are defined by applying selection criteria on the classifier score, the latter one having the higher signal purity. The kinematic variables used in the VH2L DNN are listed in Table~\ref{tab:VH2Lvariables} of the Appendix.

\subsection{The ggF and VBF categories}
Events with no $b$-tagged jets, no extra leptons, and $\etmiss < 120~\GeV$, are further classified according to the number of reconstructed jets into three jet-multiplicity groups: 0-jet, 1-jet and 2-jet, where the last one includes events with two or more jets.
The 0- and 1-jet groups are dominated by the \ggF production mode while a sizeable VBF contribution is present in the 2-jet group.
A classification with a transformer-based neural network~\cite{Vaswani2017Transformer} is applied in each of the jet multiplicity groups to further enhance the signal-to-background ratio and, in the 2-jet group, increase the VBF purity. Only the VBF production is used as a signal in the training of the corresponding neural network.

In each of the 0- and 1-jet multiplicity groups, four categories are defined.
For the 2-jet group, events are first classified into four categories targeting the VBF production and the remaining events are classified into four categories targeting \ggF production, leading to a total of 16 categories.
Within each group, the High, Medium, Low and VeryLow labels follow decreasing transformed classifier score and therefore decreasing expected signal purity.

The variables used in the classifiers are based on the muon momenta, normalised to the dimuon invariant mass to avoid sculpting of the \mmm distribution, and the momenta of the four highest-\pt jets of the event. In addition, some event-level variables are also used. The number of variables ranges between 11 and 28 depending on the jet multiplicity. All the variables are summarised in Table~\ref{tab:ggFVBFvariables} of the Appendix.

\FloatBarrier

%

%
%
%
%
%
%
%
%
%
%
%
%
%
%
%
%
%
%
%
%
%
%
%
%
%
%
%

%
%
%
%
%
%
%
%
%
%
%
%
%
%
%
%
%
%
%
%
%
%
%
%
%
%
%
%


%
\section{Signal and background modelling and systematic uncertainties}
%

%
\label{sec:modelling}

The procedures adopted to model the signal and background distributions closely follow the methodology of Refs.~\cite{HIGG-2019-14,HIGP-2024-11}. A brief description is given in the following.

The signal extraction is based on a binned maximum-likelihood fit to the invariant mass spectrum of the dimuon system
in each of the selected categories.
Analytic models are used in the fit to describe the \mmm\ distributions for both the signal and background processes.

\subsection{Signal modelling}

In the SM, the $H\to \mu\mu$ signal is predicted to be a narrow resonance with a width of $4.1\MeV$ for $m_{H}=125.09\GeV$.
The observed signal shape is thus determined by detector resolution effects on the muon momentum measurement.
A double-sided Crystal Ball function is used for the Higgs boson signal model.
This function is a modification of the Crystal Ball function~\cite{HIGG-2014-04} and consists of a Gaussian central part with a power-law tail on each side.
Since the simulated signal samples are generated with a Higgs boson mass of 125 \GeV, a shift of 90 \MeV\ is applied to the mean value of the double-sided Crystal Ball function.

For each of the 23 categories, the signal parameters are fitted to signal MC spectra summed over all production modes (\ggF, VBF, $VH$, \ttH)
assuming the relative normalisations predicted by the SM.
Within each category no significant differences are found between the signal shapes of the different production modes,
indicating that the signal parameterisation is not sensitive to the assumptions on their relative normalisations.
The width of the Gaussian component of the double-sided Crystal Ball function varies between 2.6 and 3.5\,\GeV\ depending on the category~\cite{MUON-2023-01}.

\subsection{Background modelling}

Due to the very small signal-to-background ratio, which is at the level of $0.1\%$ in the region $\mmm = 120$--$130\GeV$ before any categorisation,
an accurate determination of the background is of paramount importance.
The $\mmm$ background dimuon invariant-mass spectrum is parameterised using analytical functions whose parameters are determined from fits to the data mass spectra. The mass range used for the fit, $\mmm = 110$--$160\GeV$, is optimised
to obtain the best signal sensitivity taking into account the statistical and systematic uncertainties.

For the \ggF and VBF categories, the background is dominated by the DY process, which accounts for more than 90\%\ of the total, with small contributions from top-quark processes (mainly in the 2-jet categories) and diboson production.
In the ttH and VH categories, the dominant backgrounds are associated production of \ttZ and $VZ$ with \zmm, respectively, while the DY process, $t\bar{t}$ production and other diboson processes give minor contributions.

To ensure the required accuracy in the analytical modelling of the background dimuon invariant-mass spectrum, the following approach is adopted.
A \textit{core} function, which describes the DY mass shape inclusively, is multiplied by an \textit{empirical} function that can correct
for distortions of the mass shape due to the event selection and categorisation, higher-order theory corrections and other smaller background contributions.
The empirical functions chosen are also flexible enough to describe the background shape in categories where the dominant background is not the DY process.
The core function has no free parameters and is common to all categories, while the empirical functions have a certain number of free parameters that
are determined from fits to data independently in each category.

The core component of the background is an analytical function based on a leading-order (LO) DY line-shape
(see e.g.\ Ref.~\cite{STDM-2016-04}) using %
values from Ref.~\cite{PDG2024} for the electroweak couplings, mass and width of the $Z$ boson convolved with detector effects.
The experimental resolution in the dimuon invariant mass is found to have an important effect on the core function, since it produces a significant shape variation in the mass region just above the $Z$-boson resonance and thus influences the lower end of the fit region in the \hmm search. To take this effect into account, the LO DY line-shape is convolved with a Gaussian function with a mass-dependent resolution derived from the simulation.

The core function is multiplied by the empirical component to obtain the final background parameterisation used in the fits
to the \mmm spectra.
Several families of functions are studied for this empirical component:
power-law functions (`Power'), polynomials ('Poly'), and exponentials of polynomials (`Epoly'), as
defined in \Tab{~\ref{tab:bkgmodelling:pdflist}}.
For the VH and ttH categories, where the background is not dominated by DY events,
the empirical functions not multiplied by the core component are also considered.

\begin{table}[htb]
\centering
\caption{List of tested empirical functional forms for the background modelling. The $a_i$ parameters are obtained from the fit to the data.}
\label{tab:bkgmodelling:pdflist}
\begin{tabular}{l c}
\toprule{{Function}} & {{Expression}} \\
\midrule{PowerN}      &    $  \mmm^{(a_{0}  + a_{1} \mmm+  a_{2} \mmm^2 + ... +a_{N} \mmm^N) }  $ \\
\midrule{PolyN}        &    $  1 + a_{1} \mmm + a_{2} \mmm^2 + ... + a_{N}  \mmm^N  $ \\
\midrule{EpolyN}      &    $ e^{(a_{1} \mmm + a_{2} \mmm^2 + ... + a_{N}  \mmm^N )}  $ \\
\bottomrule
\end{tabular}
\end{table}

The criteria used to select the background functions from among those listed above and to determine the associated systematic uncertainty,
referred to as the spurious signal (SS)~\cite{HIGG-2012-27}, are described in the following.

The templates derived from the full simulation DY samples are normalised to the data in the \mmm side-bands and
for the ggF categories a reweighting using second-order polynomial functions is also applied to get a better agreement with the data side-bands.
As a first requirement, only functions able to fit the data side-bands and the fully simulated background samples in the full mass range with a $\chi^{2}$ probability of the fit greater than $1\%$ are considered.
When applying this requirement to the simulated samples, their equivalent luminosity is rescaled to a maximum value of 25 times the Run~3 data value, corresponding to an integrated luminosity of about $7.5 ~\mathrm{ab}^{-1}$.
This avoids imposing too stringent requirements on the selection of the function since in some categories the size of the simulated events can reach up to 100 times the data.

For the functions that satisfy these criteria, a spurious-signal test is performed separately in each category.
The SS are defined as the maximum absolute value of the fitted signal yields obtained in signal-plus-background fits to the background-only MC templates.
They are determined for values of $m_H$ between 120 and 130\,\GeV\ in
steps of $1\,\GeV$. Only the functions with the value of the SS below 20\% of the expected  statistical error on the signal yield in data in the mass range 120 to 130\,\GeV\ are considered.
When applying this requirement, the MC statistical uncertainty on the signal yield is subtracted from the value of the SS.
Among the functions that pass this requirement, those with the smallest number of degrees of freedom are selected in each category to minimise the statistical uncertainty, which dominates in this search.
If more than one function per category passes this last selection, the one with the smallest SS is selected.
The SS is considered as the uncertainty in the fitted signal yields from the choice of the background model for the respective category. It also addresses any potential local biases in the mass spectra close to the signal region caused by the experimental selections, such as the MVA score requirements or the procedures applied to select the muon pair associated to the Higgs boson in events with more than two muons.
The SS uncertainties are treated as uncorrelated between the different categories.

The SS uncertainties in the different categories range from a few per cent up to about 50\% of the expected statistical uncertainties on the signal yield in data,   depending on the category. The largest values are reached in the VH and ttH categories, which have less statistical precision in their corresponding samples of simulated  background events, allowing the selection of functions with SS larger than the 20\% criteria quoted above.

\subsection{Systematic uncertainties}
\label{sec:systematics}

In addition to the systematic uncertainties associated with background modelling described above, several sources of systematic uncertainty affecting the signal are considered. These are grouped into modelling uncertainties, which include uncertainties in the predictions for the different signal production modes described in Section~\ref{sec:samples}, and experimental uncertainties associated with the physics objects used in the analyses, as described in in Section~\ref{sec:selection}.

The signal modelling uncertainties include the contributions from missing higher-orders terms in the calculations,
the choice of the PDF set, the value of $\alpha_{s}$, the branching ratio and modelling of the parton shower.
Experimental uncertainties are related to calibrations of particles energies and momenta (absolute scales and resolutions)
and the efficiency of trigger, particle reconstruction, identification and isolation and jet flavour-tagging algorithms,
determined with dedicated control samples. The uncertainty on the value of the Higgs boson mass of 0.24 \GeV\ from Ref.~\cite{HIGG-2014-14} is also considered.

The  luminosity for the 2025--2026 dataset was estimated from the online luminosity measured by LUCID-2~\cite{LUCID2} and validated using combined $Z \to ee$ and $Z \to \mu \mu$ event yields~\cite{ATL-DAPR-PUB-2021-001} relative to the 2022--2024 dataset within a preliminary uncertainty of  5\%.
In combination with the 1.9\% uncertainty for the preliminary offline calibration for 2022--2024~\cite{ATL-DAPR-PUB-2025-001}, this results in a luminosity-weighted uncertainty for the Run~3 dataset of 3\%.

All systematic uncertainties, except the background modelling ones, are treated as correlated among the different categories.
A summary of the contributions of the different sources of systematic uncertainty to the measured signal strength is provided in Table~\ref{tab:syst}.
%

%
%
%


%
\section{Results}
\label{sec:results}

The signal yield is obtained by a simultaneous binned maximum-likelihood fit to the \mmm\ distributions of the 23
categories in the range 110--160\,\GeV . The chosen bin size is 0.1\,\GeV .
Confidence intervals are based on the profile-likelihood-ratio test statistic~\cite{Cowan:2010js}.
The systematic uncertainties listed in Section~\ref{sec:modelling} are implemented in the fit as nuisance
parameters constrained by additional Gaussian or log-normal likelihood terms.

The best-fit value of the signal strength parameter, defined as the ratio of the observed signal  yield to the that expected in the SM, for the Run~3 data is \muthree,
corresponding to an observed (expected) significance of $3.8 \sigma$ ($2.5 \sigma$) with respect to the hypothesis of no \hmm\ decay. The measured signal strength is in agreement with the SM prediction with a $p$-value of 18\%.

The different contributions to the uncertainty in the signal  strength  are summarised in Table~\ref{tab:syst}. They are computed by fixing the corresponding group of nuisance parameters to their best-fit value and subtracting in quadrature the updated uncertainty from the total one. The statistical uncertainty is obtained from a fit with all the nuisance parameters fixed to their best-fit values. The total uncertainty is dominated by the statistical contribution.

\begin{table}[htb]
\begin{center}
\caption{Uncertainty breakdown of the observed signal strength from the fit to the Run~3 dataset obtained with the method described in the text.}
\label{tab:syst}
\begin{tabular}{lcc}
\toprule[1.5pt]
Uncertainty source & \multicolumn{2}{c}{$\Delta\mu$} \\
\midrule[1pt]
Statistical uncertainty & \ensuremath{-}0.39 & +0.40 \\
Systematic uncertainty & \ensuremath{-}0.17 & +0.22 \\
\quad Spurious signal & \ensuremath{-}0.11 & +0.11 \\
\quad Theory & \ensuremath{-}0.07 & +0.10 \\
\quad Muon-related & \ensuremath{-}0.07 & +0.09 \\
\quad Jets and flavour tagging & \ensuremath{-}0.06 & +0.07 \\
\quad Luminosity & \ensuremath{-}0.03 & +0.06 \\
\quad Other & \ensuremath{-}0.06 & +0.08 \\
\midrule
Total & \ensuremath{-}0.43 & +0.45 \\
\bottomrule[1.5pt]
\end{tabular}
\end{center}
\end{table}

\begin{figure}[!htbp]
\centering
\subfloat[ ]{\includegraphics[width=0.48\textwidth]{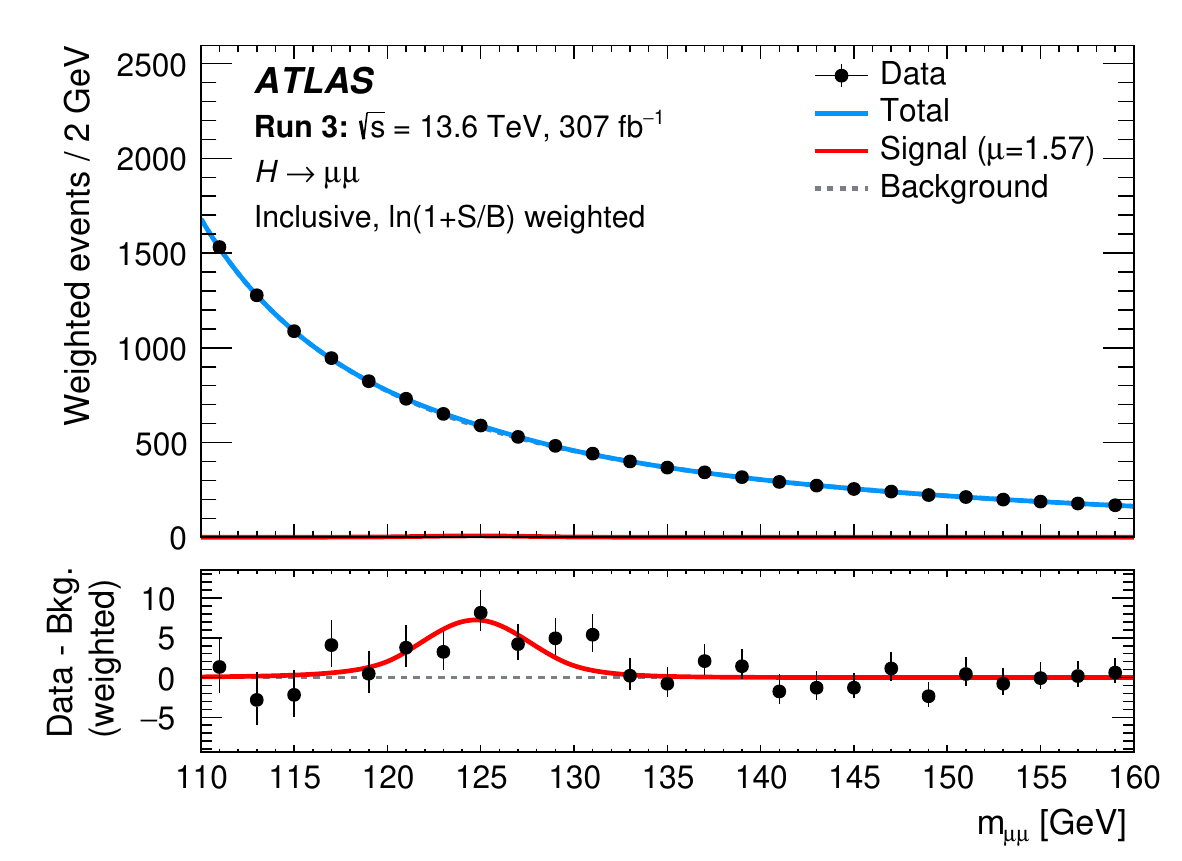}}
\subfloat[ ]{\includegraphics[width=0.48\textwidth]{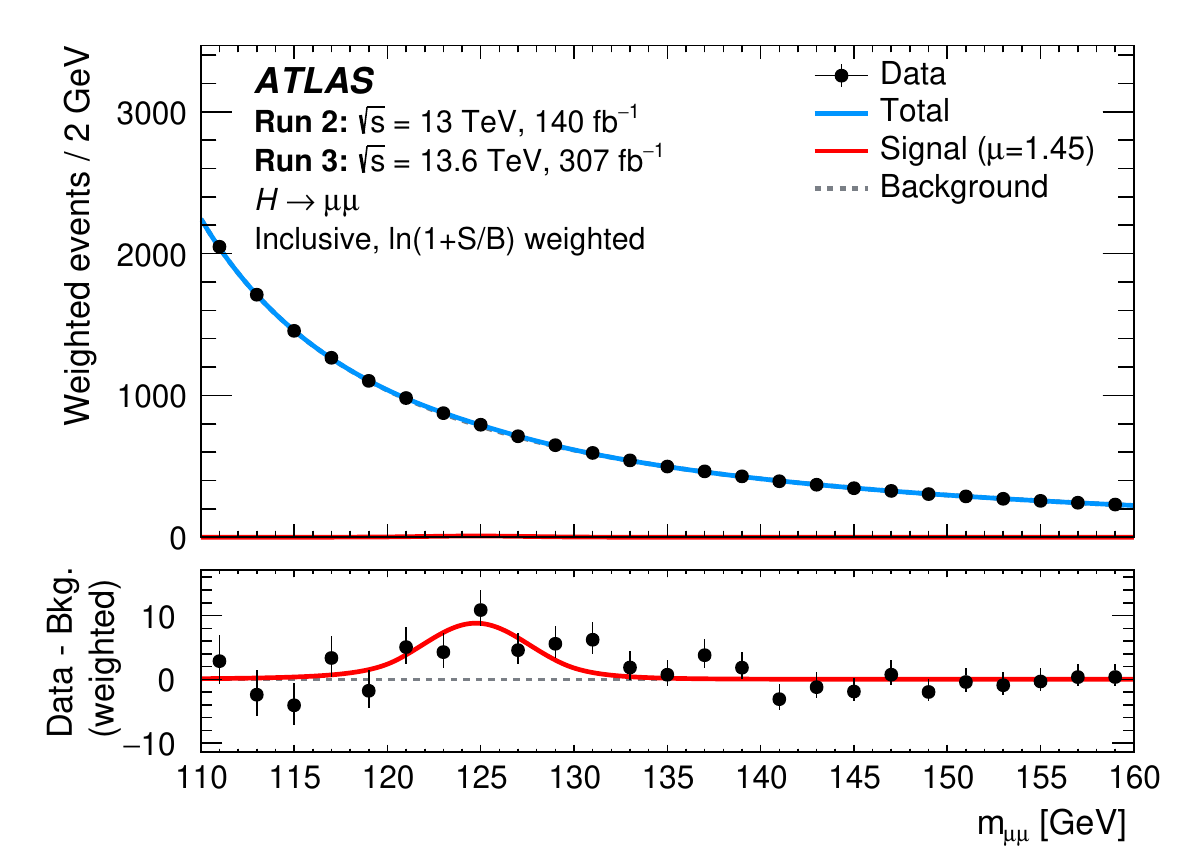}}
\caption{Dimuon invariant mass spectrum in all the analysis categories observed in data for (a) the Run~3 data set and (b) after combination with Run~2. In the top panels, the sum  of the event yields over the 23 categories weighted by $\ln(1 + \mathrm{S/B)}$ and of the signal plus background probability density functions (pdf) are shown, where S are the observed signal yields and B are the background yields derived from the fit to data in the $\mmm = 120$--$130\,\GeV$ window. The background and signal pdf are derived from the fit to the data, with S normalised to its best-fit value. The lower panels compare the fitted signal pdf, normalised to the signal best-fit value, to the difference between the data and the background model. The error bars represent the data statistical
uncertainties.}
\label{fig:results:inclusive_Mmumu}
\end{figure}

The dimuon invariant-mass spectra for the weighted sum of all  analysis categories after the signal-plus-background fit  are presented in
Figure~\ref{fig:results:inclusive_Mmumu} (a) for the Run~3 data and in (b) for the combination with the Run~2 results.
The events are weighted by $\ln(1 + \mathrm{S/B)}$, where S denotes the observed signal yields and B  the background yields derived from the global fit to the data and integrated in the $\mmm = 120$--$130\,\GeV$ window. The values for S, B and other key quantities are listed in \Tab{~\ref{tab:Results}}.

\begin{table}[tbp]
\begin{center}
\caption{Number of events observed in the $\mmm = 120$--$130\GeV$ window in data,
together with the expected signal ($\mathrm{S}$) and background ($\mathrm{B}$) yields, as derived from the combined fit to the Run~3 data with a signal strength parameter of $\mu=1.57$.  The signal yield is defined as $\mathrm{S} = \mu \times \mathrm{S_\mathrm{SM}}$, where $\mathrm{S_\mathrm{SM}}$ is the number of signal events expected in the SM. The uncertainty in $\mathrm{S_\mathrm{SM}}$ corresponds to the systematic uncertainty in the SM prediction, while the uncertainty in $\mathrm{S}$ is determined by that in $\mu$.
The uncertainty in $\mathrm{B}$ is obtained by adding in quadrature the statistical uncertainty from the fit and the SS uncertainty.
In addition the observed number of signal events divided by the square root of the number of background events ($\mathrm{S}/\sqrt{\mathrm{B}}$)
and the signal-to-background ratio (S/B) in \% for each of the 23 categories described in the text are displayed.
In the last column, the width of the Gaussian component of the double-sided Crystal Ball function $\sigma(\mathrm{m}_{\mu\mu})$ used in the signal modelling (as described in Section~\ref{sec:modelling}) is reported. }
\label{tab:Results}
\begin{tabular}{lrccccc}
\toprule
Category & Data & S & B  & $\mathrm{S}/\sqrt{\mathrm{B}}$  &  S/B [$\%$]  &  $\sigma(\mathrm{m}_{\mu\mu})$ [\GeV]\\
\midrule
VBF High             &  9          & $ 3.3 \pm 0.9       $   & $ 7.1 \pm 1.5 $ & $ 1.2 $ & 46         & 3.1 \\
VBF Medium           &  36         & $ 9.5 \pm 2.7        $   & $ 27.7 \pm 3.4 $ & $ 1.8 $ & 34         & 3.0 \\
VBF Low              &  84         & $ 13 \pm 3.6        $    & $ 77.6 \pm 5.1 $ & $ 1.5 $ & 17         & 3.0 \\
VBF Very Low         &  284        & $ 20 \pm 5.7        $    & $ 290.5 \pm 8.6 $ & $ 1.2 $ & 7          & 3.0 \\
2-jet High           &  1802       & $ 47 \pm 13         $    & $ 1752 \pm 25 $ & $ 1.1 $ & 2.7        & 3.0 \\
2-jet Medium         &  9126       & $ 120 \pm 33         $   & $ 8830 \pm 53 $ & $ 1.3 $ & 1.3        & 3.0 \\
2-jet Low            &  32630      & $ 210 \pm 60         $   & $ 32406 \pm 110 $ & $ 1.2 $ & 0.66       & 2.9 \\
2-jet Very Low       &  72452      & $ 220 \pm 61         $   & $ 72512 \pm 170 $ & $ 0.81 $ & 0.30       & 2.9 \\
1-jet High           &  1252       & $ 34 \pm 9.5        $    & $ 1272 \pm 24 $ & $ 0.95 $ & 2.7        & 2.9 \\
1-jet Medium         &  12425      & $ 140 \pm 41         $   & $ 12257 \pm 65 $ & $ 1.3 $ & 1.2        & 2.8 \\
1-jet Low            &  64895      & $ 360 \pm 100        $   & $ 64364 \pm 220 $ & $ 1.4 $ & 0.56       & 2.8 \\
1-jet Very Low       &  139229     & $ 350 \pm 100        $   & $ 139140 \pm 250 $ & $ 0.95 $ & 0.25       & 2.8 \\
0-jet High           &  17603      & $ 140 \pm 39         $   & $ 17444 \pm 71 $ & $ 1.0 $ & 0.79       & 2.6 \\
0-jet Medium         &  93487      & $ 420 \pm 120        $   & $ 92989 \pm 270 $ & $ 1.4 $ & 0.46       & 2.7 \\
0-jet Low            &  184305     & $ 490 \pm 140        $   & $ 183400 \pm 300 $ & $ 1.2 $ & 0.27       & 2.7 \\
0-jet Very Low       &  277003     & $ 360 \pm 100        $   & $ 276200 \pm 420 $ & $ 0.68 $ & 0.13       & 2.8 \\
VH4L                 &  17         & $ 1.3 \pm 0.36       $   & $ 17.2 \pm 2.1 $ & $ 0.31 $ & 7.5        & 3.3 \\
VH3L-High            &  21         & $ 2.2 \pm 0.63       $   & $ 16.0 \pm 2.2 $ & $ 0.56 $ & 14         & 3.4 \\
VH3L-Medium          &  248        & $ 7.2 \pm 2          $   & $ 214.3 \pm 7.3 $ & $ 0.49 $ & 3.4        & 3.0 \\
VH2L-High            &  26         & $ 1.5 \pm 0.43       $   & $ 25.9 \pm 3.1 $ & $ 0.30 $ & 5.8        & 3.5 \\
VH2L-Medium          &  35         & $ 0.89 \pm 0.25       $  & $ 41.6 \pm 3.8 $ & $ 0.14 $ & 2.1        & 3.5 \\
ttH-High             &  11         & $ 2.1 \pm 0.6        $   & $ 7.6 \pm 1.5 $ & $ 0.77 $ & 28         & 3.5 \\
ttH-Medium           &  141        & $ 7.4 \pm 2.1        $   & $ 142.9 \pm 7.1 $ & $ 0.62 $ & 5.2        & 3.2 \\
\bottomrule
\end{tabular}
\end{center}
\end{table}

\begin{figure}[htbp]
\centering
\includegraphics[width=0.68\textwidth]{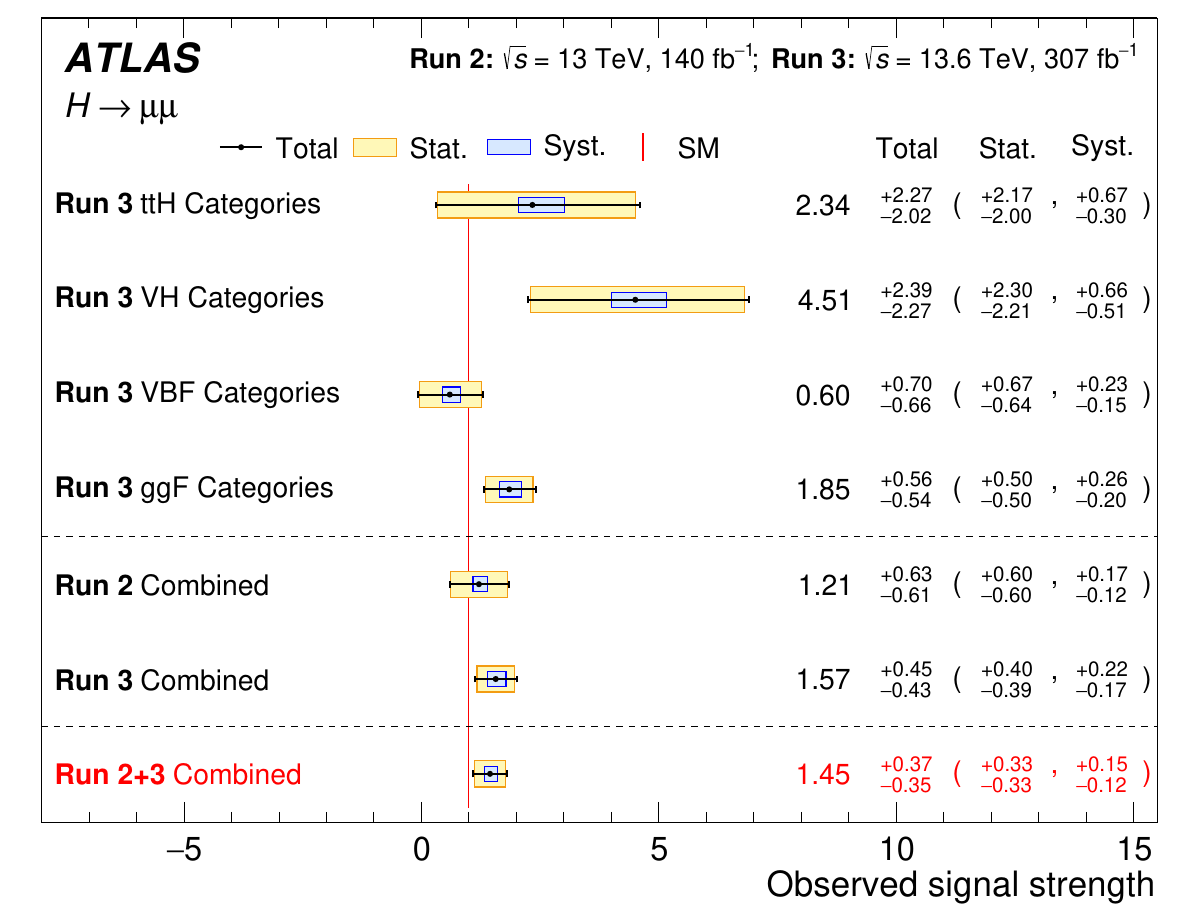}
\caption{The best-fit values of the signal strength parameters for the four major groups of categories (ttH, VH, VBF and \ggF) together with the combined values for Run~2, Run~3 and Run~2+3.}
\label{fig:results:signal_strength2}
\end{figure}

The best-fit values from a fit with four independent signal strength parameters for the major groups of categories (ttH, VH, VBF and \ggF) are shown in Figure~\ref{fig:results:signal_strength2} together with the combined value. The compatibility between the fitted signal strengths in the different categories is checked. For the full set of 23 categories the compatibility $p$-value is 45\% while for the four main groups of categories the compatibility $p$-value is 26\%.  A goodness-of-fit test is performed using the saturated model technique~\cite{CousinsSaturatedL} and returns a probability of 63\%.

The results based on the Run~3 data set is combined with the previously published Run~2 analysis~\cite{HIGG-2019-14}. In the combination, the uncertainties on the Higgs boson mass and most of the signal modelling uncertainties are treated as correlated.
The combination yields a signal strength of \mucombS, with an  observed (expected) significance of $4.3 \sigma$ ($3.0 \sigma$) with respect to the hypothesis of no \hmm\ decay.
The measured signal strength is in agreement with the SM prediction with a $p$-value of 20\%.

Assuming the SM values for the Higgs boson production cross-sections, this result can be translated into a branching ratio measurement $B(H \to \mu \mu) = (0.031 \pm 0.008$)\%, in agreement with the SM prediction of $B(H \to \mu \mu) = (0.0217 \pm 0.0004)$\%.

\FloatBarrier


%
\section{Conclusions}
\label{sec:conclusions}

A search for the rare dimuon decay of the Higgs boson is performed using the full LHC Run~3 dataset of \lumirthree\ recorded by the ATLAS detector in $pp$ collisions at $\sqrt{s}=13.6\TeV$ at the LHC. It supersedes the earlier analysis of a partial Run~3 dataset~\cite{HIGP-2024-11}, with a 39\% improvement in sensitivity owing to the larger dataset and improved analysis techniques.

The best-fit value for the SM \hmm\ signal strength parameter is found to be \muthree, corresponding to an observed (expected) significance of $3.8 \sigma$ ($2.5 \sigma$) relative to the background-only hypothesis.
These results is combined with those from the previously published Run~2 analysis~\cite{HIGG-2019-14}, yielding a signal strength of
\mucomb\ and an  observed (expected) significance of $4.3 \sigma$ ($3.0 \sigma$) with respect to the hypothesis of the absence of the \hmm\ signal. The observed significance corresponds to a probability for the background-only hypothesis of $1.8 \times 10^{-5}$ .
Assuming the SM predictions for the Higgs-boson production cross-sections, the combined result corresponds to a branching fraction of $B(H \to \mu \mu) = (0.031 \pm 0.008)$\% in agreement with the SM prediction of $B(H \to \mu \mu) = (0.0217 \pm 0.0004)$\%.

This result represents the most precise measurement of this process to date, providing strong evidence for the \(H \to \mu\mu\) decay and serving as a direct test of Yukawa couplings to second-generation fermions.


%

%

%
%

%

%

%

%
%
%

%

%

%

%
%
%
%
%
\section*{Acknowledgements}
%

%

%
%

%
%

We thank CERN for the very successful operation of the LHC and its injectors, as well as the support staff at
CERN and at our institutions worldwide without whom ATLAS could not be operated efficiently.

The crucial computing support from all WLCG partners is acknowledged gratefully, in particular from CERN, the ATLAS Tier-1 facilities at TRIUMF/SFU (Canada), NDGF (Denmark, Norway, Sweden), CC-IN2P3 (France), KIT/GridKA (Germany), INFN-CNAF (Italy), NL-T1 (Netherlands), PIC (Spain), RAL (UK) and BNL (USA), the Tier-2 facilities worldwide and large non-WLCG resource providers. Major contributors of computing resources are listed in Ref.~\cite{ATL-SOFT-PUB-2026-001}.

We gratefully acknowledge the support of ANPCyT, Argentina; YerPhI, Armenia; ARC, Australia; BMWFW and FWF, Austria; ANAS, Azerbaijan; CNPq and FAPESP, Brazil; NSERC, NRC and CFI, Canada; CERN; ANID, Chile; CAS, MOST, NSFC and FRFCU, China; Minciencias, Colombia; MEYS CR, Czech Republic; DNRF and DNSRC, Denmark; IN2P3-CNRS and CEA-DRF/IRFU, France; SRNSFG, Georgia; BMFTR, HGF and MPG, Germany; GSRI, Greece; RGC and Hong Kong SAR, China; ICHEP and Academy of Sciences and Humanities, Israel; INFN, Italy; MEXT and JSPS, Japan; CNRST, Morocco; NWO, Netherlands; RCN, Norway; MNiSW, Poland; FCT, Portugal; MNE/IFA, Romania; MSTDI, Serbia; MSSR, Slovakia; ARIS and MVZI, Slovenia; DSI/NRF, South Africa; MICIU/AEI, Spain; SRC and Wallenberg Foundation, Sweden; SERI, SNSF and Cantons of Bern and Geneva, Switzerland; NSTC, Taipei; TENMAK, T\"urkiye; STFC/UKRI, United Kingdom; DOE and NSF, United States of America.

Individual groups and members have received support from BCKDF, CANARIE, CRC and DRAC, Canada; CERN-CZ and PRIMUS, Czech Republic; COST, ERC, ERDF, Horizon 2020 and Marie Sk{\l}odowska-Curie Actions, European Union; Investissements d'Avenir Labex, Investissements d'Avenir Idex and ANR, France; DFG and AvH Foundation, Germany; Herakleitos, Thales and Aristeia programmes co-financed by EU-ESF and the Greek NSRF, Greece; BSF-NSF and MINERVA, Israel; NCN and NAWA, Poland; La Caixa Banking Foundation, CERCA and AGAUR programs from Generalitat de Catalunya and PROMETEO and GenT Programmes Generalitat Valenciana, Spain; G\"{o}ran Gustafssons Stiftelse, Sweden; The Royal Society and Leverhulme Trust, United Kingdom; Eric and Wendy Schmidt Fund for Strategic Innovation, United States of America.

In addition, individual members wish to acknowledge support from Chile: Agencia Nacional de Investigaci\'on y Desarrollo (ECOS 250025, FONDECYT 1230812, FONDECYT 1230987, FONDECYT 1240721, FONDECYT 1240864, FONDECYT 3240661); China: Fundamental Research Funds for the Central Universities (010-63263105), Chinese Ministry of Science and Technology (MOST-2023YFA1605700), National Natural Science Foundation of China (NSFC-W2543003, NSFC-W2543005); Czech Republic: Czech Science Foundation (GACR - 24-11373S), Ministry of Education Youth and Sports (ERC-CZ-LL2327, FORTE CZ.02.01.01/00/22\_008/0004632); European Union: European Research Council (BARD No. 101116429, ERC - 101219398, ERC 101089007), European Regional Development Fund (HE COFUND GA No.101081355, ERDF), Marie Sklodowska-Curie Actions (GAP-101168829); France: Agence Nationale de la Recherche (ANR-22-EDIR-0002, ANR-24-CE31-0504-01); China: Research Grants Council (GRF); Italy: Istituto Nazionale di Fisica Nucleare (LHC-MIUR - 28003/2025), Ministero dell'Università e della Ricerca (SOE2024\_0000023); Japan: Japan Society for the Promotion of Science (JSPS KAKENHI  JP25H0063, JSPS KAKENHI JP22H04944, JSPS KAKENHI JP24K23939, JSPS KAKENHI JP24KK0251, JSPS KAKENHI JP25H00650, JSPS KAKENHI JP25H01291, JSPS KAKENHI JP25K01011, JSPS KAKENHI JP25K01023, JSPS KAKENHI JP25KK0047); Netherlands: Netherlands Organisation for Scientific Research (NWO-GYBJE60164); Poland: Polish National Agency for Academic Exchange (BPN/ULM/2025/1/00241/DEC/I), Polish National Science Centre (NCN OPUS 2023/51/B/ST2/02507, NCN OPUS nr 2022/47/B/ST2/03059, UMO-2019/34/E/ST2/00393, UMO-2021/42/E/ST2/00350, UMO-2022/47/O/ST2/00148, UMO-2023/49/B/ST2/04085, UMO-2023/51/B/ST2/00920, UMO-2024/53/N/ST2/00869); Spain: Agència de Gestió d'Ajuts Universitaris i de Recerca. (AGAUR - 2023 BP 00141), Ministry of Science and Innovation (RYC2019-028510-I, RYC2020-030254-I, RYC2021-031273-I, RYC2022-038164-I); Sweden: Carl Trygger Foundation (CTS 22:2312), Swedish Research Council (VR 2021-03651, VR 2022-03845, VR 2022-04683, VR 2023-03403, VR 2023-04654, VR 2024-05311, VR 2024-05451, VR 2025-05940), Knut and Alice Wallenberg Foundation (KAW 2023.0366); United Kingdom: Royal Society (NIF-R1-231091); United States of America: U.S. Department of Energy (ECA DE-AC02-76SF00515), John Templeton Foundation (John Templeton Foundation 63206), Neubauer Family Foundation.

%
%


%
%
%
%
%
%
%
%
%

%
\clearpage
\appendix
\part*{Appendix}
\addcontentsline{toc}{part}{Appendix}
%

The input variables for the MVA discriminant used in the different production mode categories described in the text are detailed in the following tables. For all discriminants, to prevent the MVA from learning about the signal mass shape (i.e., causing potential mass sculpting), the muon transverse momenta are normalised to \mmm, with the exception of the ttH categories where the NN includes a specific distance correlation term to reduce correlation between the discriminant score and the mass.

The input variables used in the training of the NN used in the \ttH category are reported in Table~\ref{tab:ttHvariables}.
The kinematic variables used as inputs to the BDTs for the VH4L, VH3L and the DNN for the VH2L categories are detailed in
Tables~\ref{tab:VH4Lvariables},~\ref{tab:VH3Lvariables} and~\ref{tab:VH2Lvariables}, respectively.
Finally, the inputs used in the NN transformer for the \ggF and VBF categories are listed in Table~\ref{tab:ggFVBFvariables}.

\begin{table}[!htb]
\caption{Variables used in the training of the NN for the \ttH category.}
\centering
\scriptsize
\renewcommand{\arraystretch}{1.10}
\begin{tabular}{ c c }
\toprule
Input variable& Description\\
\midrule
$\pt^{\mu_1}$ & Transverse momentum of the leading muon\\[3pt]
$\pt^{\mu_2}$ & Transverse momentum of the sub-leading muon\\[3pt]
$\eta^{\mu_1}$ & Pseudorapidity of the leading muon\\[3pt]
$\eta^{\mu_2}$ & Pseudorapidity of the sub-leading muon\\[3pt]
$\phi^{\mu_1}$ & Azimuthal angle of the leading muon\\[3pt]
$\phi^{\mu_2}$ & Azimuthal angle of the sub-leading muon\\[3pt]
$N_{\mu}$ & The number of muons\\[3pt]
$\cos\theta^*$ & The angle of the negative muon in the Collins-Soper frame of the dimuon system\\[3pt]
$\pt^{j_1}$ & Transverse momentum of the leading jet\\[3pt]
$\pt^{j_2}$ & Transverse momentum of the sub-leading jet\\[3pt]
$\eta^{j_1}$ & Pseudorapidity of the leading jet\\[3pt]
$\eta^{j_2}$ & Pseudorapidity of the sub-leading jet\\[3pt]
$m_{jj}$ & Invariant mass of the dijet system\\[3pt]
$H_{\text{T}}$ & Scalar sum of jet transverse momentum\\[3pt]
$N_{\text{jet}-\text{central}}$ & Number of central jets ($|\eta|<2.5$)\\[3pt]
$N_{b-\text{jet}}$ & Number of $b$-jets (85\% WP)\\[3pt]
$E_T^{\text{miss}}$ & Missing transverse momentum\\[3pt]
$N_{e}$ & Number of electrons\\[3pt]
$\pt^{\ell_3}$ & Transverse momentum of the third lepton\\[3pt]
$\pt^{\ell_4}$ & Transverse momentum of the fourth lepton\\[3pt]
$m_{\text{sub}}$ & Invariant mass of $\ell_3$ with the opposite sign leading muon\\[3pt]
$m_{Z}^\text{Candidate}$ & Candidate $Z$ boson mass from $\ell_3$ and $\ell_4$\\[3pt]
$\Delta\phi (\ell_3,\ell_4)$ & Azimuthal angle between $\ell_3$ and $\ell_4$\\[3pt]
$\Delta\eta (H, W)$ & Pseudorapidity separation between the dimuon system and $\ell_3$\\[3pt]
$m_{\text{Lep}}^t$ & Transverse mass of leptonic $t$ decay\\[3pt]
$m_{\text{Had}}^t$ & Mass of hadronic $t$ decay\\[3pt]
$m_{\text{Lep}}^W$ & Transverse mass of leptonic $W$ decay\\[3pt]
$m_{\text{Had}}^W$ & Mass of hadronic $W$ decay\\[3pt]
\bottomrule
\end{tabular}
\label{tab:ttHvariables}
\end{table}

\begin{table}[htbp]
\caption{Variables used as BDT inputs for the VH4L category. The first pair of leptons refers to the $Z$ boson candidate while the 2nd pair of leptons refers to the $H$ boson candidate.}
\label{tab:VH4Lvariables}
\centering
\scriptsize
\renewcommand{\arraystretch}{1.10}
\begin{tabular}{ l c }
\toprule
Input variable  & Description  \\
\midrule
$p_\text{T}^{\text{pair}_1}/m_{\text{pair}1}$ &  The transverse momentum of the first pair of leptons scaled by its invariant mass. \\
$p_\text{T}^{\text{pair}_2}/m_{\text{pair}2}$ &  The transverse momentum of the second pair of leptons scaled by its invariant mass. \\
$p_\text{T}(_{\mathrlap{\text{lead-}\ell}}^{{\text{pair}_2}}~)/m_{\text{pair}2}$ &  The transverse momenta of the leading lepton in the second pair scaled by its invariant mass.\\
$\Delta R (\text{lead-}\ell,\text{2nd-}\ell)$ & The $\Delta R$ between the two leading leptons in the event. \\
$\log_{10}(-t)$ & The event Mandelstam $t$-variable computed from the reconstructed $Z$ and $H$ bosons.\\
$\log_{10}(-u)$ & The event Mandelstam $u$-variable computed from the reconstructed $Z$ and $H$ bosons.\\
$H_\text{T}/m_{4\ell}$ &  The scalar sum of the four leptons \pt scaled by the $4\ell$ invariant mass. \\
${\pt}_1/m_{4\ell}$ &  The $\pt$ of the leading lepton in the event scaled by the $4\ell$ invariant mass.\\
${\pt}_2/m_{4\ell}$ &  The $\pt$ of the second lepton in the event scaled by the $4\ell$ invariant mass.\\
${\pt}_3/m_{4\ell}$ &  The $\pt$ of the third lepton in the event scaled by the $4\ell$ invariant mass.\\
$\alpha_{\makebox{\tiny COM}} (\ell^{+}_1,\ell^{-}_1)$ & The opening angle between the leptons in pair$_{1}$ in the centre of mass frame.\\
$\alpha_{\makebox{\tiny COM}} (\ell^{+}_2,\ell^{-}_2)$ & The opening angle between the leptons in pair$_{2}$ in the centre of mass frame.\\
$|\eta_{\text{forward}}|$ & The absolute value of the pseudorapidity of the most forward pair. \\
$|\theta_{\makebox{\tiny COM}} (\text{pair}_2)-\pi/2|$ & Polar angle of the $H$-candidate pair (or pair$_2$) in the centre-of-mass frame.\\
$\Delta\phi(\ell^{+}_1,\ell^{-}_1)$ & Azimuthal angle between the leptons in pair$_{1}$.\\
\bottomrule
\end{tabular}
\end{table}

\begin{table}[htb]
\centering
\caption{Variables used as inputs for the BDT trained using XGBoost for the VH3L channel along with their descriptions.}
\scriptsize
\renewcommand{\arraystretch}{1.10}
\begin{tabular}{l  c}
\toprule
Input variable & Description \\
\midrule
$\Delta\phi(H, E_\text{T}^{\mathrm{miss}})$ & Azimuthal angle between Higgs boson muon pair and missing transverse momentum\\
$p_\text{T}^{\ell_W}$ & Transverse momentum of $W$ boson lepton\\
$m_\text{T}$ & Transverse mass of $W$ boson candidate\\
$\Delta\phi(H, \ell_W)$ & Azimuthal angle between Higgs boson muon pair and $W$ boson lepton\\
$\Delta\eta(H, \ell_W)$ & Pseudorapidity separation between Higgs boson muon pair and $W$ boson lepton\\
$E_\text{T}^{\mathrm{miss}}$ & Missing transverse momentum\\
$p_\text{T}^{j_1}$ & Transverse momentum of leading jet\\
$N_\mu$ & Number of muons\\
$N_{\mathrm{jets}}$ & Number of jets\\
$\cos\theta^*_{H\to \mu\mu}$ & Polar angle between negative muon momentum in Higgs boson rest frame and boost direction of Higgs boson in lab frame\\
$\Delta R(\mu^+_H, \mu^-_H)$ & Angular distance between Higgs boson candidate muons\\
$m_{\ell\ell\ell}$ & Invariant mass of three leptons \\
\bottomrule
\end{tabular}
\label{tab:VH3Lvariables}
\end{table}

\begin{table}[htbp]
\caption{Variables used as DNN inputs for the VH2L category.}
\label{tab:VH2Lvariables}
\centering
\scriptsize
\renewcommand{\arraystretch}{1.10}
\begin{tabular}{l  c }
\toprule
Input variable                                &  Description                                                          \\
\midrule
$p_{\text{T}}^{\mu_1} / m_{\mu\mu}$                  & Leading muon transverse momentum                                         \\
$p_{\text{T}}^{\mu_2} / m_{\mu\mu}$                  & Subleading muon transverse momentum                                      \\
$E_{\text{T}}^{\text{miss}} / m_{\mu\mu}$            & Missing transverse momentum                                               \\
$p_{\text{T}}^{\mu\mu} / m_{\mu\mu}$                 & FSR-corrected dimuon transverse momentum                                  \\
$m_{\text{T}}^{\text{sys}} / m_{\mu\mu}$             & Transverse mass of the $\mu\mu + E_{\text{T}}^{\text{miss}}$ system       \\
$m_{\text{T2}} / m_{\mu\mu}$                         & Stransverse mass of the $\mu\mu + E_{\text{T}}^{\text{miss}}$ system       \\
$p_{\text{T}}^{\mu\mu} / E_{\text{T}}^{\text{miss}}$ & Ratio of dimuon $p_{\text{T}}^{\mu\mu}$ to $E_{\text{T}}^{\text{miss}}$   \\
$E_{\text{T}}^{\text{miss}}\text{ sig.}$             & Object-based missing transverse momentum significance                     \\
$V_{\text{T}} / H_{\text{T}}$                        & Ratio of vector sum to scalar sum of transverse momenta                   \\
$\cos\theta^*$                                       & Cosine of the decay angle in the Collins--Soper frame                     \\
$\Delta R(\mu_1, \mu_2)$                             & Angular separation between the leading and subleading muons                \\
$\Delta\phi(E_{\text{T}}^{\text{miss}}, \mu\mu)$     & Azimuthal angle between $E_{\text{T}}^{\text{miss}}$ and the dimuon system   \\
$N_j$                                                & Reconstructed jet multiplicity                                              \\
\bottomrule
\end{tabular}
\end{table}

\begin{table*}[htbp]
\centering
\scriptsize
\renewcommand{\arraystretch}{1.08}
\caption{Summary of transformer training variables in each jet multiplicity channel. An ``$ \circ $'' indicates that the variable is used in the corresponding classifier. The particle-kinematic inputs contain two muons and zero, one or up to four jets depending on the jet multiplicity region.
The Gap activity variable$^{\dag}$ is the weighted sum of $p_{\mathrm{T}}$ of the additional jets present in the pseudorapidity gap between the two leading jets. The weight is based on the pseudorapidity gap difference between the jets. If no additional jets are present the variable is set to 0.}
\begin{tabular}{p{0.10\textwidth}|p{0.60\textwidth}  |c|c|c }
\toprule
Variable & Description & $n_j = 0$ & $n_j = 1$ & $n_j \geq 2$ and VBF \\
\midrule
\(p_{\mathrm{T}}\) & Transverse momentum of each muon and jet & $ \circ $ & $ \circ $ & $ \circ $ \\
\(\eta\) & Pseudorapidity of each selected muon and jet & $ \circ $ & $ \circ $ & $ \circ $ \\
\(\phi\) & Azimuthal angle of each selected muon and jet & $ \circ $ & $ \circ $ & $ \circ $ \\
\(q\) & Charge of each particle input & $ \circ $ & $ \circ $ & $ \circ $ \\
Particle type & Identifier distinguishing muons and jets & $ \circ $ & $ \circ $ & $ \circ $ \\
Particle mask & Indicator specifying whether a particle entry is present or padded  & $  $ & $  $ & $ \circ $ \\
\hline
\(p_{\mathrm{T}}^{\mu\mu}\) & Transverse momentum of the dimuon system & $ \circ $ & $ \circ $ & $ \circ $ \\
\(y_{\mu\mu}\) & Rapidity of the dimuon system & $ \circ $ & $ \circ $ & $ \circ $ \\
\(\cos\theta^*\) & Decay angle of the negative muon in the Collins--Soper frame & $ \circ $ & $ \circ $ & $ \circ $ \\
\(E_{\mathrm{T}}^{\mathrm{miss}}\) & Magnitude of the missing transverse momentum & $ \circ $ & $ \circ $ & $ \circ $ \\
\(\phi^*_{\mu\mu}\) & Azimuthal angle of the positive muon in the Collins--Soper frame & $ \circ $ & $ \circ $ & $ \circ $ \\
\hline
\(p_{\mathrm{T}}^{j_1}\) & Transverse momentum of the leading jet & & $ \circ $ & $ \circ $ \\
\(\eta_{j_1}\) & Pseudorapidity of the leading jet & & $ \circ $ & $ \circ $ \\
\(\Delta\phi_{j_1,\mu\mu}\) & Azimuthal-angle difference between the leading jet and dimuon system & & $ \circ $ & $ \circ $ \\
\hline
\(p_{\mathrm{T}}^{j_2}\) & Transverse momentum of the subleading jet & & & $ \circ $ \\
\(\eta_{j_2}\) & Pseudorapidity of the subleading jet & & & $ \circ $ \\
\(\Delta\phi_{j_2,\mu\mu}\) & Azimuthal-angle difference between the subleading jet and dimuon system & & & $ \circ $ \\
\(p_{\mathrm{T}}^{jj}\) & Transverse momentum of the dijet system & & & $ \circ $ \\
\(y_{jj}\) & Rapidity of the dijet system & & & $ \circ $ \\
\(\Delta\phi_{jj,\mu\mu}\) & Azimuthal-angle difference between the dijet and dimuon systems & & & $ \circ $ \\
\(\Delta\eta_{jj}\) & Absolute pseudorapidity separation of the two leading jets & & & $ \circ $ \\
\(m_{jj}\) & Invariant mass of the dijet system & & & $ \circ $ \\
\(H_{\mathrm{T}}\) & Event scalar transverse-momentum sum after subtracting the selected muons & & & $ \circ $ \\
\(p_{\mathrm{T}}\) balance & Vector-balance ratio of the dimuon system and the two leading jets & & & $ \circ $ \\
\(y_{\mathrm{rel}}\) &  Product of the differences between each jet and the dimuon system rapidities & & & $ \circ $ \\
Gap activity$^{\dag}$ & Gaussian-weighted activity of additional jets in the leading-jet rapidity interval & & & $ \circ $ \\
\(y_{\mu\mu j_1}\) & Absolute rapidity of the dimuon-plus-leading-jet system & & & $ \circ $ \\
\(\min\lvert\Delta\eta_{\mu\mu,j}\rvert\) & Minimum absolute pseudorapidity separation between the dimuon system and either of the two leading jets & & & $ \circ $ \\
\bottomrule
\end{tabular}
\label{tab:ggFVBFvariables}
\end{table*}

\FloatBarrier


%
%
%
%
%
%

%
%

%
%
\printbibliography

@article{Heinemeyer:2013tqa,
      author      = "{LHC Higgs Cross Section Working Group}",
      title         = "{Handbook of LHC Higgs Cross Sections: 3. Higgs Properties}",
      journal      = "CERN-2013-004",
      year         = "2013",
      eprint         = "1307.1347",
      archivePrefix   = "arXiv",
      primaryClass   = "hep-ph",
      doi                  = "10.5170/CERN-2013-004",
      SLACcitation   = "%%CITATION = ARXIV:1307.1347;%%",
}

@article{Roe:2004na,
    author         = "Roe, Byron P. and Yang, Hai-Jun and Zhu, Ji
                      and Liu, Yong and Stancu, Ion and McGregor, Gordon",
    title          = "{Boosted decision trees as an alternative to
                      artificial neural networks for particle identification}",
    journal        = "Nucl. Instrum. Meth. A",
    volume         = "543",
    number         = "2-3",
    pages          = "577--584",
    year           = "2005",
    doi            = "10.1016/j.nima.2004.12.018",
    eprint         = "physics/0408124",
    archivePrefix  = "arXiv",
    primaryClass   = "physics"
}

@article{Chen:2016btl, 
    author = "Chen, Tianqi and Guestrin, Carlos", 
    title = "{XGBoost: A Scalable Tree Boosting System}", 
    eprint = "1603.02754", 
    archivePrefix = "arXiv", 
    primaryClass = "cs.LG", 
    doi = "10.1145/2939672.2939785", 
    month = "3", 
    year = "2016" 
}

@inproceedings{Vaswani2017Transformer,
  author        = {Vaswani, Ashish and Shazeer, Noam and Parmar, Niki
                   and Uszkoreit, Jakob and Jones, Llion and Gomez, Aidan N.
                   and Kaiser, {\L}ukasz and Polosukhin, Illia},
  title         = {Attention Is All You Need},
  booktitle     = {Advances in Neural Information Processing Systems},
  volume        = {30},
  pages         = {5998--6008},
  year          = {2017},
  eprint        = {1706.03762},
  archivePrefix = {arXiv},
  primaryClass  = {cs.CL}
}

@article{Abe:2017jqo,
author = "Abe, Tomohiro and Sato, Ryosuke and Yagyu, Kei",
title = "{Muon specific two-Higgs-doublet model}",
eprint = "1705.01469",
archivePrefix = "arXiv",
primaryClass = "hep-ph",
doi = "10.1007/JHEP07(2017)012",
journal = "JHEP",
volume = "07",
pages = "012",
year = "2017"
}

@article{Dery:2013rta,
      author         = "Dery, Avital and Efrati, Aielet and Hochberg, Yonit and Nir, Yosef",
      title          = "{What if $BR(h\rightarrow\mu\mu)/BR(h\rightarrow\tau\tau) \neq m_\mu^2/m_\tau^2$?}",
      journal        = "JHEP",
      volume         = "05",
      year           = "2013",
      pages          = "039",
      doi            = "10.1007/JHEP05(2013)039",
      eprint         = "1302.3229",
      archivePrefix  = "arXiv",
      primaryClass   = "hep-ph",
      SLACcitation   = "%%CITATION = ARXIV:1302.3229;%%"
}

@article{PDG2024,
    author = "{Particle Data Group}", 
    collaboration = {Particle Data Group},
    title = {Review of Particle Physics},
    journal = {Phys. Rev. D},
    volume = {110},
    pages = {030001},
    year = {2024},
    doi = {10.1103/PhysRevD.110.030001}
}

@article{CousinsSaturatedL,
  title={Generalization of Chisquare Goodness-of-Fit Test for Binned Data Using Saturated Models, with Application to Histograms},
  author={Robert D. Cousins},
  year={2013},
  journal={},
  url={http://www.physics.ucla.edu/~cousins/stats/cousins_saturated.pdf}
}

@article{Anastasiou:2008tj,
      author         = "Anastasiou, Charalampos and Boughezal, Radja and
                        Petriello, Frank",
      title          = "{Mixed QCD-electroweak corrections to Higgs boson
                        production in gluon fusion}",
      journal        = "JHEP",
      volume         = "04",
      year           = "2009",
      pages          = "003",
      doi            = "10.1088/1126-6708/2009/04/003",
      eprint         = "0811.3458",
      archivePrefix  = "arXiv",
      primaryClass   = "hep-ph",
      SLACcitation   = "%%CITATION = ARXIV:0811.3458;%%"
}

@article{Beenakker:2002nc,
      author         = "Beenakker, W. and Dittmaier, S. and Kramer, M. and
                        Plumper, B. and Spira, M. and Zerwas, P. M.",
      title          = "{NLO QCD corrections to $t\bar{t}H$ production in hadron
                        collisions}",
      journal        = "Nucl. Phys. B",
      volume         = "653",
      year           = "2003",
      pages          = "151-203",
      doi            = "10.1016/S0550-3213(03)00044-0",
      eprint         = "hep-ph/0211352",
      archivePrefix  = "arXiv",
      XprimaryClass   = "hep-ph",
      reportNumber   = "DESY-02-177, EDINBURGH-2002-18, MPI-PHT-2002-70,
                        PSI-PR-02-22",
      SLACcitation   = "%%CITATION = HEP-PH/0211352;%%"
}

@article{Dawson:2003zu,
      author         = "Dawson, S. and Jackson, C. and Orr, L. H. and Reina, L.
                        and Wackeroth, D.",
      title          = "{Associated Higgs boson production with top quarks at the CERN Large
                        Hadron Collider: NLO QCD corrections}",
      journal        = "Phys. Rev. D",
      volume         = "68",
      year           = "2003",
      pages          = "034022",
      doi            = "10.1103/PhysRevD.68.034022",
      eprint         = "hep-ph/0305087",
      archivePrefix  = "arXiv",
      XprimaryClass   = "hep-ph",
      reportNumber   = "BNL-HET-03-9, FSU-HEP-2003-0503, UB-HET-03-02",
      SLACcitation   = "%%CITATION = HEP-PH/0305087;%%"
}

@article{Yu:2014cka,
      author         = "Zhang, Yu and Ma, Wen-Gan and Zhang, Ren-You and Chen,
                        Chong and Guo, Lei",
      title          = "{QCD NLO and EW NLO corrections to $t\bar{t}H$ production
                        with top quark decays at hadron collider}",
      journal        = "Phys. Lett. B",
      volume         = "738",
      year           = "2014",
      pages          = "1-5",
      doi            = "10.1016/j.physletb.2014.09.022",
      eprint         = "1407.1110",
      archivePrefix  = "arXiv",
      primaryClass   = "hep-ph",
      SLACcitation   = "%%CITATION = ARXIV:1407.1110;%%"
}

@article{Frixione:2015zaa,
      author         = "Frixione, S. and Hirschi, V. and Pagani, D. and Shao, H.-S. and Zaro, M.",
      title          = "{Electroweak and QCD corrections to top-pair
                        hadroproduction in association with heavy bosons}",
      journal        = "JHEP",
      volume         = "06",
      year           = "2015",
      pages          = "184",
      doi            = "10.1007/JHEP06(2015)184",
      eprint         = "1504.03446",
      archivePrefix  = "arXiv",
      primaryClass   = "hep-ph",
      reportNumber   = "CERN-PH-TH-2015-083, CP3-15-10, LPN15-022,
                        SLAC-PUB-16253",
      SLACcitation   = "%%CITATION = ARXIV:1504.03446;%%"
}

@article{Djouadi_2019,
   title={HDECAY: Twenty++ years after},
   volume={238},
   DOI={10.1016/j.cpc.2018.12.010},
   journal={Comput. Phys. Commun.},
   publisher={Elsevier BV},
   author={Djouadi, Abdelhak and Kalinowski, Jan and Mühlleitner, Margarete and Spira, Michael},
   year={2019},
   pages={214–231}
}

@article{Kasieczka_2020,
   title={Robust Jet Classifiers through Distance Correlation},
   volume={125},
   DOI={10.1103/physrevlett.125.122001},
   number={12},
   journal={Phys. Rev. Lett.},
   pages={122001},
   publisher={American Physical Society (APS)},
   author={Kasieczka, Gregor and Shih, David},
   year={2020},
   month=sep 
}

@techreport{ATLAS:2012cpa,
    author = "{ATLAS Collaboration}",
    title = "{Reconstruction of collinear final-state-radiation photons in $Z$ decays to muons in $\sqrt{s}=7\text{ TeV}$ proton-proton collisions}",
    institution = "CERN",
    address = "Geneva",
    number = "ATLAS-CONF-2012-143",
    year = "2012",
    month = "11",
    url = "https://cds.cern.ch/record/1491697"
}

@misc{abadi2016tensorflowlargescalemachinelearning,
      title={TensorFlow: A system for large-scale machine learning}, 
      author={Martín Abadi and Paul Barham and Jianmin Chen and Zhifeng Chen and Andy Davis and Jeffrey Dean and Matthieu Devin and Sanjay Ghemawat and Geoffrey Irving and Michael Isard and Manjunath Kudlur and Josh Levenberg and Rajat Monga and Sherry Moore and Derek G. Murray and Benoit Steiner and Paul Tucker and Vijay Vasudevan and Pete Warden and Martin Wicke and Yuan Yu and Xiaoqiang Zheng},
      year={2016},
      eprint={1605.08695},
      archivePrefix={arXiv},
      primaryClass={cs.DC},
}

@misc{karlberg2024adinterimrecommendationshiggs,
      title={Ad interim recommendations for the Higgs boson production cross sections at $\sqrt{s} = 13.6$ TeV}, 
      author={Alexander Karlberg and Julie Malcles and Bernhard Mistlberger and Roberto Di Nardo and Syed Haider Abidi and Robin Hayes and Alexander Huss and Stephen Jones and Gaetano Barone and Jiayi Chen and Stephane Cooperstein and Silvia Ferrario Ravasio and Mathieu Pellen and Hannah Arnold and Alessandro Calandri and Suman Chatterjee and Giancarlo Ferrera and Ciaran Williams and Malgorzata Worek and Marco Zaro and Chayanit Asawatangtrakuldee and Tim Barklow and Michael Spira and Marius Wiesemann},
      year={2024},
      eprint={2402.09955},
      archivePrefix={arXiv},
      primaryClass={hep-ph},
%      url={https://arxiv.org/abs/2402.09955}, 
}

@Article{MUON-2023-01,
    author         = "{ATLAS Collaboration}",
    title          = "{Muon measurement performance of the ATLAS experiment with $\sqrt{s}$=13.6~TeV $pp$ collisions collected in 2022, 2023, and 2024 at the LHC}",
    year           = "2026",
    reportNumber   = "CERN-EP-2026-315",
    %eprint         = "XXX",
    %archivePrefix  = "arXiv",
    %primaryClass   = "hep-ex",
}

@Article{Cacciari:2008gp,
     author    = "Cacciari, Matteo and Salam, Gavin P. and Soyez, Gregory",
     title     = "{The anti-\(k_{t}\) jet clustering algorithm}",
     journal   = "JHEP",
     volume    = "04",
     year      = "2008",
     pages     = "063",
     eprint    = "0802.1189",
     archivePrefix = "arXiv",
     primaryClass  =  "hep-ph",
     doi       = "10.1088/1126-6708/2008/04/063",
     SLACcitation  = "%%CITATION = 0802.1189;%%"
}

@Article{Fastjet,
      author         = "Cacciari, Matteo and Salam, Gavin P. and Soyez, Gregory",
      title          = "{FastJet user manual}",
      journal        = "Eur. Phys. J. C",
      volume         = "72",
      year           = "2012",
      pages          = "1896",
      doi            = "10.1140/epjc/s10052-012-1896-2",
      eprint         = "1111.6097",
      archivePrefix  = "arXiv",
      primaryClass   = "hep-ph",
      reportNumber   = "CERN-PH-TH-2011-297",
      SLACcitation   = "%%CITATION = ARXIV:1111.6097;%%"
}

@Article{Ball:2022oua,
      author         = "Ball, Richard D and others",
      title          = "{The PDF4LHC21 combination of global PDF fits for the LHC Run III}",
      journal        = "J. Phys. G",
      volume         = "49",
      year           = "2022",
      pages          = "080501",
      doi            = "10.1088/1361-6471/ac7216",
      eprint         = "2203.05506",
      archivePrefix  = "arXiv",
      primaryClass   = "hep-ph",
      reportNumber   = "Edinburgh 2021/31, FERMILAB-PUB-22-121-QIS-SCD-T, MSUHEP-22-010,
                        Nikhef 2021-033, SMU-HEP-22-01",
      SLACcitation   = "%%CITATION = ARXIV:2203.05506;%%"
}

@article{Ball:2012cx,
      author         = "{NNPDF Collaboration} and Ball, Richard D. and others",
      title          = "{Parton distributions with LHC data}",
      journal        = "Nucl. Phys. B",
      volume         = "867",
      year           = "2013",
      pages          = "244",
      doi            = "10.1016/j.nuclphysb.2012.10.003",
      eprint         = "1207.1303",
      archivePrefix  = "arXiv",
      primaryClass   = "hep-ph",
      reportNumber   = "EDINBURGH-2012-08, IFUM-FT-997, FR-PHENO-2012-014,
                        RWTH-TTK-12-25, CERN-PH-TH-2012-037, SFB-CPP-12-47\,
                        --CERN-PH-TH-2012-037",
      SLACcitation   = "%%CITATION = ARXIV:1207.1303;%%"
}

@article{Ball:2014uwa,
      author         = "{NNPDF Collaboration} and Ball, Richard D. and others",
      title          = "{Parton distributions for the LHC run II}",
      journal        = "JHEP",
      volume         = "04",
      year           = "2015",
      pages          = "040",
      doi            = "10.1007/JHEP04(2015)040",
      eprint         = "1410.8849",
      archivePrefix  = "arXiv",
      primaryClass   = "hep-ph",
      reportNumber   = "EDINBURGH-2014-15, IFUM-1034-FT, CERN-PH-TH-2013-253,
                        OUTP-14-11P, CAVENDISH-HEP-14-11",
      SLACcitation   = "%%CITATION = ARXIV:1410.8849;%%"
}

@article{Sjostrand:2014zea,
      author         = "Sj{\"o}strand, Torbj{\"o}rn and Ask, Stefan and Christiansen,
                        Jesper R. and Corke, Richard and Desai, Nishita and Ilten,
                        Philip and Mrenna, Stephen and Prestel, Stefan and
                        Rasmussen, Christine O. and Skands, Peter Z.",
      title          = "{An introduction to PYTHIA 8.2}",
      journal        = "Comput. Phys. Commun.",
      volume         = "191",
      year           = "2015",
      pages          = "159",
      doi            = "10.1016/j.cpc.2015.01.024",
      eprint         = "1410.3012",
      archivePrefix  = "arXiv",
      primaryClass   = "hep-ph",
      reportNumber   = "LU-TP-14-36, MCNET-14-22, CERN-PH-TH-2014-190,
                        FERMILAB-PUB-14-316-CD, DESY-14-178, SLAC-PUB-16122,
                        --FERMILAB-PUB-14-316-CD",
      SLACcitation   = "%%CITATION = ARXIV:1410.3012;%%"
}

@Article{Bierlich:2022pfr,
    author        = {Bierlich, Christian and Chakraborty, Smita and Desai, Nishita and Gellersen, Leif and Helenius, Ilkka and Ilten, Philip and Lönnblad, Leif and Mrenna, Stephen and Prestel, Stefan and Preuss, Christian T. and Sjöstrand, Torbjörn and Skands, Peter and Utheim, Marius and Verheyen, Rob},
    title         = "{A comprehensive guide to the physics and usage of PYTHIA 8.3}",
    journal       = {SciPost Phys. Codebases},
    pages         = {8},
    year          = {2022},
    publisher     = {SciPost},
    doi           = {10.21468/SciPostPhysCodeb.8},
    eprint        = "2203.11601",
    archivePrefix = "arXiv",
    primaryClass  = "hep-ph",
    reportNumber  = "LU-TP 22-16, MCNET-22-04, FERMILAB-PUB-22-227-SCD",
}

@Article{Nason:2004rx,
      author         = "Nason, Paolo",
      title          = "{A new method for combining NLO QCD with shower Monte Carlo algorithms}",
      journal        = "JHEP",
      volume         = "11",
      pages          = "040",
      doi            = "10.1088/1126-6708/2004/11/040",
      year           = "2004",
      eprint         = "hep-ph/0409146",
      archivePrefix  = "arXiv",
}

@Article{Frixione:2007vw,
      author         = "Frixione, Stefano and Nason, Paolo and Oleari, Carlo",
      title          = "{Matching NLO QCD computations with parton shower
                        simulations: the POWHEG method}",
      journal        = "JHEP",
      volume         = "11",
      pages          = "070",
      doi            = "10.1088/1126-6708/2007/11/070",
      year           = "2007",
      eprint         = "0709.2092",
      archivePrefix  = "arXiv",
      primaryClass   = "hep-ph",
}

@Article{Alioli:2010xd,
      author         = "Alioli, Simone and Nason, Paolo and Oleari, Carlo and Re,
                        Emanuele",
      title          = "{A general framework for implementing NLO calculations in
                        shower Monte Carlo programs: the POWHEG BOX}",
      journal        = "JHEP",
      volume         = "06",
      pages          = "043",
      doi            = "10.1007/JHEP06(2010)043",
      year           = "2010",
      eprint         = "1002.2581",
      archivePrefix  = "arXiv",
      primaryClass   = "hep-ph",
}

@article{Hamilton:2012rf,
      author         = "Hamilton, Keith and Nason, Paolo and Oleari, Carlo and
                        Zanderighi, Giulia",
      title          = "{Merging H/W/Z + 0 and 1 jet at NLO with no merging
                        scale: a path to parton shower + NNLO matching}",
      journal        = "JHEP",
      volume         = "05",
      year           = "2013",
      pages          = "082",
      doi            = "10.1007/JHEP05(2013)082",
      eprint         = "1212.4504",
      archivePrefix  = "arXiv",
      primaryClass   = "hep-ph",
      reportNumber   = "CERN-PH-TH-2012-356",
      SLACcitation   = "%%CITATION = ARXIV:1212.4504;%%"
}

@article{Hamilton:2012np,
      author         = "Hamilton, Keith and Nason, Paolo and Zanderighi, Giulia",
      title          = "{MINLO: multi-scale improved NLO}",
      journal        = "JHEP",
      volume         = "10",
      year           = "2012",
      pages          = "155",
      doi            = "10.1007/JHEP10(2012)155",
      eprint         = "1206.3572",
      archivePrefix  = "arXiv",
      primaryClass   = "hep-ph",
      reportNumber   = "CERN-PH-TH-2012-166, OUTP-12-11P, MCNET-12-07",
      SLACcitation   = "%%CITATION = ARXIV:1206.3572;%%"
}

@article{Re:2010bp,
      author         = "Re, Emanuele",
      title          = "{Single-top \(Wt\)-channel production matched with parton
                        showers using the POWHEG method}",
      journal        = "Eur. Phys. J. C",
      volume         = "71",
      year           = "2011",
      pages          = "1547",
      doi            = "10.1140/epjc/s10052-011-1547-z",
      eprint         = "1009.2450",
      archivePrefix  = "arXiv",
      primaryClass   = "hep-ph",
      reportNumber   = "IPPP-10-74, DCPT-10-148",
      SLACcitation   = "%%CITATION = ARXIV:1009.2450;%%"
}

@article{Frixione:2007nw,
      author         = "Frixione, Stefano and Ridolfi, Giovanni and Nason, Paolo",
      title          = "{A positive-weight next-to-leading-order Monte Carlo for
                        heavy flavour hadroproduction}",
      journal        = "JHEP",
      volume         = "09",
      pages          = "126",
      doi            = "10.1088/1126-6708/2007/09/126",
      year           = "2007",
      eprint         = "0707.3088",
      archivePrefix  = "arXiv",
      primaryClass   = "hep-ph",
      SLACcitation   = "%%CITATION = ARXIV:0707.3088;%%",
}

@article{deFlorian:2016spz,
      author         = "de Florian, D. and others",
      title          = "{Handbook of LHC Higgs Cross Sections: 4. Deciphering the Nature of the Higgs Sector}",
      collaboration  = "LHC Higgs Cross Section Working Group",
      doi            = "10.23731/CYRM-2017-002",
      year           = "2017",
      eprint         = "1610.07922",
      archivePrefix  = "arXiv",
      primaryClass   = "hep-ph",
      reportNumber   = "FERMILAB-FN-1025-T, CERN-2017-002-M",
      SLACcitation   = "%%CITATION = ARXIV:1610.07922;%%"
}

@Article{Hoeche:2009rj,
      author         = "H{\"o}che, Stefan and Krauss, Frank and Schumann, Steffen and Siegert, Frank",
      title          = "{QCD matrix elements and truncated showers}",
      journal        = "JHEP",
      volume         = "05",
      pages          = "053",
      doi            = "10.1088/1126-6708/2009/05/053",
      year           = "2009",
      eprint         = "0903.1219",
      archivePrefix  = "arXiv",
      primaryClass   = "hep-ph",
}

@Article{Gleisberg:2008fv,
      author         = "Gleisberg, Tanju and H{\"o}che, Stefan",
      title          = "{Comix, a new matrix element generator}",
      journal        = "JHEP",
      volume         = "12",
      pages          = "039",
      doi            = "10.1088/1126-6708/2008/12/039",
      year           = "2008",
      eprint         = "0808.3674",
      archivePrefix  = "arXiv",
      primaryClass   = "hep-ph",
}

@Article{Schumann:2007mg,
      author         = "Schumann, Steffen and Krauss, Frank",
      title          = "{A parton shower algorithm based on Catani--Seymour dipole factorisation}",
      journal        = "JHEP",
      volume         = "03",
      pages          = "038",
      doi            = "10.1088/1126-6708/2008/03/038",
      year           = "2008",
      eprint         = "0709.1027",
      archivePrefix  = "arXiv",
      primaryClass   = "hep-ph",
}

@article{Hoeche:2012yf,
      author         = "H{\"o}che, Stefan and Krauss, Frank and Sch{\"o}nherr, Marek and
                        Siegert, Frank",
      title          = "{QCD matrix elements + parton showers. The NLO case}",
      journal        = "JHEP",
      volume         = "04",
      year           = "2013",
      pages          = "027",
      doi            = "10.1007/JHEP04(2013)027",
      eprint         = "1207.5030",
      archivePrefix  = "arXiv",
      primaryClass   = "hep-ph",
      reportNumber   = "SLAC-PUB-15191, IPPP-12-52, DCPT-12-104, LPN12-081,
                        FR-PHENO-2012-017, MCNET-12-09, --FR-PHENO-2012-017",
      SLACcitation   = "%%CITATION = ARXIV:1207.5030;%%"
}

@article{Bothmann:2019yzt,
      author = "Bothmann, Enrico and others",
      title = "{Event generation with Sherpa 2.2}",
      journal = "SciPost Phys.",
      volume = "7",
      year = "2019",
      number = "3",
      pages = "034",
      doi = "10.21468/SciPostPhys.7.3.034",
      reportNumber = "FERMILAB-PUB-19-218-T, SLAC-PUB-17433, IPPP/19/42, MCNET-19-11",
      eprint = "1905.09127",
      archivePrefix = "arXiv",
      primaryClass = "hep-ph",
}

@article{Hoeche:2011fd,
      author         = "H{\"o}che, Stefan and Krauss, Frank and Sch{\"o}nherr, Marek and
                        Siegert, Frank",
      title          = "{A critical appraisal of NLO+PS matching methods}",
      journal        = "JHEP",
      volume         = "09",
      year           = "2012",
      pages          = "049",
      doi            = "10.1007/JHEP09(2012)049",
      eprint         = "1111.1220",
      archivePrefix  = "arXiv",
      primaryClass   = "hep-ph",
      reportNumber   = "SLAC-PUB-14661, IPPP-11-67, DCPT-11-134, LPN11-58,
                        FR-PHENO-2011-019, MCNET-11-24",
      SLACcitation   = "%%CITATION = ARXIV:1111.1220;%%"
}

@article{Catani:2001cc,
      author         = "Catani, S. and Krauss, F. and Webber, B. R. and Kuhn, R.",
      title          = "{QCD Matrix Elements + Parton Showers}",
      journal        = "JHEP",
      volume         = "11",
      year           = "2001",
      pages          = "063",
      doi            = "10.1088/1126-6708/2001/11/063",
      eprint         = "hep-ph/0109231",
      archivePrefix  = "arXiv",
      reportNumber   = "CERN-TH-2000-367, CAVENDISH-HEP-00-03",
      SLACcitation   = "%%CITATION = HEP-PH/0109231;%%"
}

@article{Cascioli:2011va,
      author         = "Cascioli, Fabio and Maierh{\"o}fer, Philipp and Pozzorini, Stefano",
      title          = "{Scattering Amplitudes with Open Loops}",
      journal        = "Phys. Rev. Lett.",
      volume         = "108",
      year           = "2012",
      pages          = "111601",
      doi            = "10.1103/PhysRevLett.108.111601",
      eprint         = "1111.5206",
      archivePrefix  = "arXiv",
      primaryClass   = "hep-ph",
      reportNumber   = "ZU-TH-23-11, LPN11-66",
      SLACcitation   = "%%CITATION = ARXIV:1111.5206;%%"
}

@article{Denner:2016kdg,
      author         = "Denner, Ansgar and Dittmaier, Stefan and Hofer, Lars",
      title          = "{\textsc{Collier}: A fortran-based complex one-loop library in
                        extended regularizations}",
      journal        = "Comput. Phys. Commun.",
      volume         = "212",
      year           = "2017",
      pages          = "220-238",
      doi            = "10.1016/j.cpc.2016.10.013",
      eprint         = "1604.06792",
      archivePrefix  = "arXiv",
      primaryClass   = "hep-ph",
      reportNumber   = "FR-PHENO-2016-003, ICCUB-16-016",
      SLACcitation   = "%%CITATION = ARXIV:1604.06792;%%"
}

@article{Hamilton:2013fea,
      author         = "Hamilton, Keith and Nason, Paolo and Re, Emanuele and
                        Zanderighi, Giulia",
      title          = "{NNLOPS simulation of Higgs boson production}",
      journal        = "JHEP",
      volume         = "10",
      year           = "2013",
      pages          = "222",
      doi            = "10.1007/JHEP10(2013)222",
      eprint         = "1309.0017",
      archivePrefix  = "arXiv",
      primaryClass   = "hep-ph",
      reportNumber   = "MCNET-13-11, CERN-PH-TH-2013-205, OUTP-13-18P",
      SLACcitation   = "%%CITATION = ARXIV:1309.0017;%%"
}

@article{Hamilton:2015nsa,
      author         = "Hamilton, Keith and Nason, Paolo and Zanderighi, Giulia",
      title          = "{Finite quark-mass effects in the NNLOPS POWHEG+MiNLO
                        Higgs generator}",
      journal        = "JHEP",
      volume         = "05",
      year           = "2015",
      pages          = "140",
      doi            = "10.1007/JHEP05(2015)140",
      eprint         = "1501.04637",
      archivePrefix  = "arXiv",
      primaryClass   = "hep-ph",
      reportNumber   = "CERN-PH-TH-2015-006",
      SLACcitation   = "%%CITATION = ARXIV:1501.04637;%%"
}

@article{Campbell:2012am,
      author         = "Campbell, John M. and Ellis, R. Keith and Frederix,
                        Rikkert and Nason, Paolo and Oleari, Carlo and Williams,
                        Ciaran",
      title          = "{NLO Higgs boson production plus one and two jets using
                        the POWHEG BOX, MadGraph4 and MCFM}",
      journal        = "JHEP",
      volume         = "07",
      year           = "2012",
      pages          = "092",
      doi            = "10.1007/JHEP07(2012)092",
      eprint         = "1202.5475",
      archivePrefix  = "arXiv",
      primaryClass   = "hep-ph",
      reportNumber   = "FERMILAB-PUB-12-040-T, CERN-PH-TH-2012-048",
      SLACcitation   = "%%CITATION = ARXIV:1202.5475;%%"
}

@article{Catani:2007vq,
      author         = "Catani, Stefano and Grazzini, Massimiliano",
      title          = "{Next-to-Next-to-Leading-Order Subtraction Formalism in Hadron Collisions and
                        its Application to Higgs-Boson Production at the Large Hadron Collider}",
      journal        = "Phys. Rev. Lett.",
      volume         = "98",
      year           = "2007",
      pages          = "222002",
      doi            = "10.1103/PhysRevLett.98.222002",
      eprint         = "hep-ph/0703012",
      archivePrefix  = "arXiv",
      SLACcitation   = "%%CITATION = HEP-PH/0703012;%%"
}

@article{Nason:2009ai,
      author         = "Nason, Paolo and Oleari, Carlo",
      title          = "{NLO Higgs boson production via vector-boson fusion
                        matched with shower in POWHEG}",
      journal        = "JHEP",
      volume         = "02",
      year           = "2010",
      pages          = "037",
      doi            = "10.1007/JHEP02(2010)037",
      eprint         = "0911.5299",
      archivePrefix  = "arXiv",
      primaryClass   = "hep-ph",
      SLACcitation   = "%%CITATION = ARXIV:0911.5299;%%"
}

@article{Anastasiou:2016cez,
      author         = "Anastasiou, Charalampos and Duhr, Claude and Dulat, Falko
                        and Furlan, Elisabetta and Gehrmann, Thomas and Herzog,
                        Franz and Lazopoulos, Achilleas and Mistlberger, Bernhard",
      title          = "{High precision determination of the gluon fusion Higgs
                        boson cross-section at the LHC}",
      journal        = "JHEP",
      volume         = "05",
      year           = "2016",
      pages          = "058",
      doi            = "10.1007/JHEP05(2016)058",
      eprint         = "1602.00695",
      archivePrefix  = "arXiv",
      primaryClass   = "hep-ph",
      reportNumber   = "CP3-16-01, ZU-TH-27-15, NIKHEF-2016-004,
                        CERN-TH-2016-006",
      SLACcitation   = "%%CITATION = ARXIV:1602.00695;%%"
}

@article{Anastasiou:2015ema,
      author         = "Anastasiou, Charalampos and Duhr, Claude and Dulat, Falko
                        and Herzog, Franz and Mistlberger, Bernhard",
      title          = "{Higgs Boson Gluon-Fusion Production in QCD at Three
                        Loops}",
      journal        = "Phys. Rev. Lett.",
      volume         = "114",
      year           = "2015",
      pages          = "212001",
      doi            = "10.1103/PhysRevLett.114.212001",
      eprint         = "1503.06056",
      archivePrefix  = "arXiv",
      primaryClass   = "hep-ph",
      reportNumber   = "CERN-PH-TH-2015-055, CP3-15-07",
      SLACcitation   = "%%CITATION = ARXIV:1503.06056;%%"
}

@article{Dulat:2018rbf,
      author         = "Dulat, Falko and Lazopoulos, Achilleas and Mistlberger, Bernhard",
      title          = "{iHixs 2 -- Inclusive Higgs cross sections}",
      journal        = "Comput. Phys. Commun.",
      volume         = "233",
      year           = "2018",
      pages          = "243-260",
      doi            = "10.1016/j.cpc.2018.06.025",
      eprint         = "1802.00827",
      archivePrefix  = "arXiv",
      primaryClass   = "hep-ph",
      reportNumber   = "CERN-TH-2018-019, SLAC-PUB-17222",
      SLACcitation   = "%%CITATION = ARXIV:1802.00827;%%"
}

@article{Harlander:2009mq,
      author         = "Harlander, Robert V. and Ozeren, Kemal J.",
      title          = "{Finite top mass effects for hadronic Higgs production at
                        next-to-next-to-leading order}",
      journal        = "JHEP",
      volume         = "11",
      year           = "2009",
      pages          = "088",
      doi            = "10.1088/1126-6708/2009/11/088",
      eprint         = "0909.3420",
      archivePrefix  = "arXiv",
      primaryClass   = "hep-ph",
      reportNumber   = "WUB-09-10",
      SLACcitation   = "%%CITATION = ARXIV:0909.3420;%%"
}

@article{Harlander:2009bw,
      author         = "Harlander, Robert V. and Ozeren, Kemal J.",
      title          = "{Top mass effects in Higgs production at
                        next-to-next-to-leading order QCD: Virtual corrections}",
      journal        = "Phys. Lett. B",
      volume         = "679",
      year           = "2009",
      pages          = "467-472",
      doi            = "10.1016/j.physletb.2009.08.012",
      eprint         = "0907.2997",
      archivePrefix  = "arXiv",
      primaryClass   = "hep-ph",
      reportNumber   = "WUB-09-08",
      SLACcitation   = "%%CITATION = ARXIV:0907.2997;%%"
}

@article{Harlander:2009my,
      author         = "Harlander, Robert V. and Mantler, Hendrik and Marzani,
                        Simone and Ozeren, Kemal J.",
      title          = "{Higgs production in gluon fusion at
                        next-to-next-to-leading order QCD for finite top mass}",
      journal        = "Eur. Phys. J. C",
      volume         = "66",
      year           = "2010",
      pages          = "359-372",
      doi            = "10.1140/epjc/s10052-010-1258-x",
      eprint         = "0912.2104",
      archivePrefix  = "arXiv",
      primaryClass   = "hep-ph",
      reportNumber   = "WUB-09-18, MAN-HEP-2009-44",
      SLACcitation   = "%%CITATION = ARXIV:0912.2104;%%"
}

@article{Pak:2009dg,
      author         = "Pak, Alexey and Rogal, Mikhail and Steinhauser, Matthias",
      title          = "{Finite top quark mass effects in NNLO Higgs boson
                        production at LHC}",
      journal        = "JHEP",
      volume         = "02",
      year           = "2010",
      pages          = "025",
      doi            = "10.1007/JHEP02(2010)025",
      eprint         = "0911.4662",
      archivePrefix  = "arXiv",
      primaryClass   = "hep-ph",
      reportNumber   = "SFB-CPP-09-116, TTP09-43",
      SLACcitation   = "%%CITATION = ARXIV:0911.4662;%%"
}

@article{Actis:2008ug,
      author         = "Actis, Stefano and Passarino, Giampiero and Sturm,
                        Christian and Uccirati, Sandro",
      title          = "{NLO electroweak corrections to Higgs boson production at
                        hadron colliders}",
      journal        = "Phys. Lett. B",
      volume         = "670",
      year           = "2008",
      pages          = "12-17",
      doi            = "10.1016/j.physletb.2008.10.018",
      eprint         = "0809.1301",
      archivePrefix  = "arXiv",
      primaryClass   = "hep-ph",
      reportNumber   = "PITHA-08-20, SFB-CPP-08-62, TTP08-38",
      SLACcitation   = "%%CITATION = ARXIV:0809.1301;%%"
}

@article{Actis:2008ts,
      author         = "Actis, Stefano and Passarino, Giampiero and Sturm,
                        Christian and Uccirati, Sandro",
      title          = "{NNLO computational techniques: The cases \(H \to \gamma\gamma\) and \(H \to gg\)}",
      journal        = "Nucl. Phys. B",
      volume         = "811",
      year           = "2009",
      pages          = "182-273",
      doi            = "10.1016/j.nuclphysb.2008.11.024",
      eprint         = "0809.3667",
      archivePrefix  = "arXiv",
      primaryClass   = "hep-ph",
      reportNumber   = "PITHA-08-24, SFB-CPP-08-73, TTP08-42",
      SLACcitation   = "%%CITATION = ARXIV:0809.3667;%%"
}

@article{Bonetti:2018ukf,
      author         = "Bonetti, Marco and Melnikov, Kirill and Tancredi,
                        Lorenzo",
      title          = "{Higher order corrections to mixed QCD-EW contributions
                        to Higgs boson production in gluon fusion}",
      journal        = "Phys. Rev. D",
      volume         = "97",
      year           = "2018",
      number         = "5",
      pages          = "056017",
      doi            = "10.1103/PhysRevD.97.056017",
      eprint         = "1801.10403",
      archivePrefix  = "arXiv",
      primaryClass   = "hep-ph",
      reportNumber   = "CERN-TH-2018-011, TTP18-004",
      SLACcitation   = "%%CITATION = ARXIV:1801.10403;%%",
      related = "Bonetti:2018ukf-err",
      relatedstring  = "Erratum:",
}

@article{Aglietti:2004nj,
      author         = "Aglietti, U. and Bonciani, R. and Degrassi, G. and
                        Vicini, A.",
      title          = "{Two-loop light fermion contribution to Higgs production
                        and decays}",
      journal        = "Phys. Lett. B",
      volume         = "595",
      year           = "2004",
      pages          = "432-441",
      doi            = "10.1016/j.physletb.2004.06.063",
      eprint         = "hep-ph/0404071",
      archivePrefix  = "arXiv",
      reportNumber   = "ROME1-1373-04, FREIBURG-THEP-04-05, RM3-TH-04-06,
                        IFUM-788-FT",
      SLACcitation   = "%%CITATION = HEP-PH/0404071;%%"
}

@article{Ciccolini:2007jr,
     author         = "Ciccolini, M. and Denner, Ansgar and Dittmaier, S.",
     title          = "{Strong and Electroweak Corrections to the Production of a Higgs Boson + 2 Jets via Weak Interactions at the Large Hadron Collider}",
     journal        = "Phys. Rev. Lett.",
     volume         = "99",
     pages          = "161803",
     doi            = "10.1103/PhysRevLett.99.161803",
     year           = "2007",
     eprint         = "0707.0381",
     archivePrefix  = "arXiv",
     primaryClass   = "hep-ph",
}

@Article{Ciccolini:2007ec,
    author    = "Ciccolini, Mariano and Denner, Ansgar and Dittmaier, Stefan",
    title     = "{Electroweak and QCD corrections to Higgs production via
                 vector-boson fusion at the CERN LHC}",
    journal   = "Phys. Rev. D",
    volume    = "77",
    year      = "2008",
    pages     = "013002",
    eprint    = "0710.4749",
    archivePrefix = "arXiv",
    primaryClass  =  "hep-ph",
    doi       = "10.1103/PhysRevD.77.013002",
    SLACcitation  = "%%CITATION = 0710.4749;%%"
}

@Article{Bolzoni:2010xr,
    author    = "Bolzoni, Paolo and Maltoni, Fabio and Moch, Sven-Olaf and
                 Zaro, Marco",
    title     = "{Higgs Boson Production via Vector-Boson Fusion at Next-to-Next-to-Leading Order in QCD}",
    journal   = "Phys. Rev. Lett.",
    volume    = "105",
    year      = "2010",
    pages     = "011801",
    eprint    = "1003.4451",
    archivePrefix = "arXiv",
    primaryClass  =  "hep-ph",
    doi       = "10.1103/PhysRevLett.105.011801",
    SLACcitation  = "%%CITATION = 1003.4451;%%"
}

@article{Djouadi:1997yw,
    author    = "Djouadi, A. and Kalinowski, J. and Spira, M.",
    title     = "{HDECAY: a program for Higgs boson decays in the Standard
                 Model and its  supersymmetric extension}",
    journal   = "Comput. Phys. Commun.",
    volume    = "108",
    year      = "1998",
    pages     = "56",
    eprint    = "hep-ph/9704448",
    archivePrefix = "arXiv",
    doi       = "10.1016/S0010-4655(97)00123-9",
    reportNumber   = "DESY-97-079, IFT-96-29, PM-97-04",
    SLACcitation  = "%%CITATION = HEP-PH/9704448;%%"
}

@article{Spira:1997dg,
      author         = "Spira, Michael",
      title          = "{QCD Effects in Higgs Physics}",
      journal        = "Fortsch. Phys.",
      volume         = "46",
      year           = "1998",
      pages          = "203-284",
      doi            = "10.1002/(SICI)1521-3978(199804)46:3<203::AID-PROP203>3.0.CO;2-4",
      eprint         = "hep-ph/9705337",
      archivePrefix  = "arXiv",
      reportNumber   = "CERN-TH-97-068, CERN-TH-97-68",
      SLACcitation   = "%%CITATION = HEP-PH/9705337;%%"
}

@article{Luisoni:2013cuh,
    author = "Luisoni, Gionata and Nason, Paolo and Oleari, Carlo and Tramontano, Francesco",
    title = "{\(HW^{\pm}/HZ\) + 0 and 1 jet at NLO with the POWHEG BOX interfaced to GoSam and their merging within MiNLO}",
    eprint = "1306.2542",
    archivePrefix = "arXiv",
    primaryClass = "hep-ph",
    doi = "10.1007/JHEP10(2013)083",
    journal = "JHEP",
    volume = "10",
    pages = "083",
    year = "2013"
}

@article{Cullen:2011ac,
    author = "Cullen, Gavin and Greiner, Nicolas and Heinrich, Gudrun and Luisoni, Gionata and Mastrolia, Pierpaolo and Ossola, Giovanni and Reiter, Thomas and Tramontano, Francesco",
    title = "{Automated one-loop calculations with GoSam}",
    eprint = "1111.2034",
    archivePrefix = "arXiv",
    primaryClass = "hep-ph",
    reportNumber = "CERN-PH-TH-2011-272, MPP-2011-132, DESY-11-203, IPPP-11-72, DCPT-11-144, EDINBURGH-2011-32",
    doi = "10.1140/epjc/s10052-012-1889-1",
    journal = "Eur. Phys. J. C",
    volume = "72",
    pages = "1889",
    year = "2012"
}

@article{Djouadi:2006bz,
      author         = "Djouadi, A. and M{\"u}hlleitner, M. M. and Spira, M.",
      title          = "{Decays of Supersymmetric Particles: the Program SUSY-HIT
                        (SUspect-SdecaY-Hdecay-InTerface)}",
      booktitle      = "{Proceedings, Physics at LHC, 3rd Conference}",
      venue          = "Cracow, Poland",
      eventdate      = "2006-07-03/2006-07-08",
      journal        = "Acta Phys. Polon. B",
      volume         = "38",
      year           = "2007",
      pages          = "635-644",
      eprint         = "hep-ph/0609292",
      archivePrefix  = "arXiv",
      reportNumber   = "CERN-PH-TH-2006-200",
      SLACcitation   = "%%CITATION = HEP-PH/0609292;%%"
}

@article{Bredenstein:2006ha,
      author         = "Bredenstein, A. and Denner, Ansgar and Dittmaier, S. and Weber, M. M.",
      title          = "{Radiative corrections to the semileptonic and hadronic
                        Higgs-boson decays \(H \to WW / ZZ \to 4\) fermions}",
      journal        = "JHEP",
      volume         = "02",
      year           = "2007",
      pages          = "080",
      doi            = "10.1088/1126-6708/2007/02/080",
      eprint         = "hep-ph/0611234",
      archivePrefix  = "arXiv",
      reportNumber   = "KEK-CP-187, KEK-PREPRINT-2006-47, MPP-2006-138,
                        PSI-PR-06-11, WUB-06-08",
      SLACcitation   = "%%CITATION = HEP-PH/0611234;%%"
}

@article{Bredenstein:2006rh,
      author         = "Bredenstein, A. and Denner, Ansgar and Dittmaier, S. and Weber, M. M.",
      title          = "{Precise predictions for the Higgs-boson decay $H \to WW/ZZ \to 4$ leptons}",
      journal        = "Phys. Rev. D",
      volume         = "74",
      year           = "2006",
      pages          = "013004",
      doi            = "10.1103/PhysRevD.74.013004",
      eprint         = "hep-ph/0604011",
      archivePrefix  = "arXiv",
      reportNumber   = "MPP-2005-24, PSI-PR-06-05",
      SLACcitation   = "%%CITATION = HEP-PH/0604011;%%"
}

@article{Bredenstein:2006nk,
      author         = "Bredenstein, A. and Denner, Ansgar and Dittmaier, S. and Weber, M. M.",
      title          = "{Precision calculations for the Higgs decays \(H \to ZZ/WW \to 4\) leptons}",
      booktitle      = "{Proceedings, 8th DESY Workshop on Elementary Particle
                        Theory: Loops and Legs in Quantum Field Theory}",
      venue          = "Eisenach, Germany",
      eventdate      = "2006-04-23/2006-04-28",
      journal        = "Nucl. Phys. Proc. Suppl.",
      volume         = "160",
      year           = "2006",
      pages          = "131-135",
      doi            = "10.1016/j.nuclphysbps.2006.09.104",
      eprint         = "hep-ph/0607060",
      archivePrefix  = "arXiv",
      reportNumber   = "PSI-PR-06-09",
      SLACcitation   = "%%CITATION = HEP-PH/0607060;%%"
}

@article{Ciccolini:2003jy,
      author         = "Ciccolini, M. L. and Dittmaier, S. and Kr{\"a}mer, M.",
      title          = "{Electroweak radiative corrections to associated \(WH\) and
                        \(ZH\) production at hadron colliders}",
      journal        = "Phys. Rev. D",
      volume         = "68",
      year           = "2003",
      pages          = "073003",
      doi            = "10.1103/PhysRevD.68.073003",
      eprint         = "hep-ph/0306234",
      archivePrefix  = "arXiv",
      reportNumber   = "EDINBURGH-2003-05, MPI-PHT-2003-24",
      SLACcitation   = "%%CITATION = HEP-PH/0306234;%%"
}

@article{Brein:2003wg,
      author         = "Brein, Oliver and Djouadi, Abdelhak and Harlander, Robert",
      title          = "{NNLO QCD corrections to the Higgs-strahlung processes at
                        hadron colliders}",
      journal        = "Phys. Lett. B",
      volume         = "579",
      year           = "2004",
      pages          = "149-156",
      doi            = "10.1016/j.physletb.2003.10.112",
      eprint         = "hep-ph/0307206",
      archivePrefix  = "arXiv",
      reportNumber   = "MPP-2003-35, CERN-TH-2003-161, PM-03-16",
      SLACcitation   = "%%CITATION = HEP-PH/0307206;%%"
}

@article{Brein:2011vx,
      author         = "Brein, Oliver and Harlander, Robert V. and Wiesemann, Marius and Zirke, Tom",
      title          = "{Top-quark mediated effects in hadronic Higgs-Strahlung}",
      journal        = "Eur. Phys. J. C",
      volume         = "72",
      year           = "2012",
      pages          = "1868",
      doi            = "10.1140/epjc/s10052-012-1868-6",
      eprint         = "1111.0761",
      archivePrefix  = "arXiv",
      primaryClass   = "hep-ph",
      reportNumber   = "CERN-PH-TH-2011-268, FR-PHENO-2011-016, WUB-11-15",
      SLACcitation   = "%%CITATION = ARXIV:1111.0761;%%"
}

@article{Altenkamp:2012sx,
      author         = "Altenkamp, Lukas and Dittmaier, Stefan and Harlander,
                        Robert V. and Rzehak, Heidi and Zirke, Tom J. E.",
      title          = "{Gluon-induced Higgs-strahlung at next-to-leading order
                        QCD}",
      journal        = "JHEP",
      volume         = "02",
      year           = "2013",
      pages          = "078",
      doi            = "10.1007/JHEP02(2013)078",
      eprint         = "1211.5015",
      archivePrefix  = "arXiv",
      primaryClass   = "hep-ph",
      reportNumber   = "CERN-PH-TH-2012-312, FR-PHENO-2012-023, WUB-12-21",
      SLACcitation   = "%%CITATION = ARXIV:1211.5015;%%"
}

@article{Denner:2014cla,
      author         = "Denner, Ansgar and Dittmaier, Stefan and Kallweit, Stefan
                        and M{\"u}ck, Alexander",
      title          = "{HAWK 2.0: A Monte Carlo program for Higgs production
                        in vector-boson fusion and Higgs strahlung at hadron
                        colliders}",
      journal        = "Comput. Phys. Commun.",
      volume         = "195",
      year           = "2015",
      pages          = "161-171",
      doi            = "10.1016/j.cpc.2015.04.021",
      eprint         = "1412.5390",
      archivePrefix  = "arXiv",
      primaryClass   = "hep-ph",
      reportNumber   = "FR-PHENO-2014-013, MITP-14-101, TTK-14-36",
      SLACcitation   = "%%CITATION = ARXIV:1412.5390;%%"
}

@article{Brein:2012ne,
      author         = "Brein, Oliver and Harlander, Robert V. and Zirke, Tom J.
                        E.",
      title          = "{vh@nnlo -- Higgs Strahlung at hadron colliders}",
      journal        = "Comput. Phys. Commun.",
      volume         = "184",
      year           = "2013",
      pages          = "998-1003",
      doi            = "10.1016/j.cpc.2012.11.002",
      eprint         = "1210.5347",
      archivePrefix  = "arXiv",
      primaryClass   = "hep-ph",
      SLACcitation   = "%%CITATION = ARXIV:1210.5347;%%"
}

@article{Harlander:2014wda,
      author         = "Harlander, Robert V. and Kulesza, Anna and Theeuwes,
                        Vincent and Zirke, Tom",
      title          = "{Soft gluon resummation for gluon-induced Higgs
                        Strahlung}",
      journal        = "JHEP",
      volume         = "11",
      year           = "2014",
      pages          = "082",
      doi            = "10.1007/JHEP11(2014)082",
      eprint         = "1410.0217",
      archivePrefix  = "arXiv",
      primaryClass   = "hep-ph",
      reportNumber   = "MS-TP-14-17, WUB-14-10, LPN14-112",
      SLACcitation   = "%%CITATION = ARXIV:1410.0217;%%"
}

@article{Harlander:2018yio,
      author         = "Harlander, Robert V. and Klappert, Jonas and Liebler,
                        Stefan and Simon, Lukas",
      title          = "{vh@nnlo-v2: new physics in Higgs Strahlung}",
      journal        = "JHEP",
      volume         = "05",
      year           = "2018",
      pages          = "089",
      doi            = "10.1007/JHEP05(2018)089",
      eprint         = "1802.04817",
      archivePrefix  = "arXiv",
      primaryClass   = "hep-ph",
      reportNumber   = "KA-TP-01-2018, TTK-17-47",
      SLACcitation   = "%%CITATION = ARXIV:1802.04817;%%"
}

@Article{Cowan:2010js,
   Author = {Cowan, Glen and Cranmer, Kyle and Gross, Eilam and Vitells, Ofer},
   Title = "{Asymptotic formulae for likelihood-based tests of new physics}",
   Journal = {Eur. Phys. J. C},
   Volume = {71},
   Year = {2011},
   Pages = {1554},
   doi = "10.1140/epjc/s10052-011-1554-0",
   Eprint = "1007.1727",
   Archiveprefix = {arXiv},
   Primaryclass = {physics.data-an},
   related = "Cowan:2010js-err",
   relatedstring  = "Erratum:",
}

@online{chollet2015keras,
      author         = {Chollet, Fran\c{c}ois and others},
      title          = {Keras},
      year           = {2015},
      url            = {https://keras.io},
}

@Article{Werner:2005jf,
    author = {Werner, Klaus and Liu, Fu-Ming and Pierog, Tanguy},
    title = "{Parton ladder splitting and the rapidity dependence of transverse momentum spectra in deuteron--gold collisions at the BNL Relativistic Heavy Ion Collider}",
    journal       = {Phys. Rev. C},
    volume         = {74},
    pages          = {044902},
    year          = {2006},
    doi = {10.1103/PhysRevC.74.044902},
    eprint = "hep-ph/0506232",
    archivePrefix = "arXiv",
}

@Article{Pierog:2013ria,
    author = {Pierog, T. and Karpenko, Iu. and Katzy, J. M. and Yatsenko, E. and Werner, K.},
    title = "{EPOS LHC: Test of collective hadronization with data measured at the CERN Large Hadron Collider}",
    journal = {Phys. Rev. C},
    volume = {92},
    pages = {034906},
    year = {2015},
    doi = {10.1103/PhysRevC.92.034906},
    eprint = "1306.0121",
    archivePrefix = "arXiv",
    primaryClass = "hep-ph",
    reportNumber = "DESY-13-125",
}

@Article{PERF-2007-01,
    author         = "{ATLAS Collaboration}",
    title          = "{The ATLAS Experiment at the CERN Large Hadron Collider}",
    journal        = "JINST",
    volume         = "3",
    year           = "2008",
    pages          = "S08003",
    doi            = "10.1088/1748-0221/3/08/S08003",
    primaryClass   = "hep-ex",
}

@Article{HIGG-2012-27,
    author         = "{ATLAS Collaboration}",
    title          = "{Observation of a new particle in the search for the Standard Model Higgs boson with the ATLAS detector at the LHC}",
    journal        = "Phys. Lett. B",
    volume         = "716",
    year           = "2012",
    pages          = "1",
    doi            = "10.1016/j.physletb.2012.08.020",
    reportNumber   = "CERN-PH-EP-2012-218",
    eprint         = "1207.7214",
    archivePrefix  = "arXiv",
    primaryClass   = "hep-ex",
}

@Article{HIGG-2013-17,
    author         = "{ATLAS Collaboration}",
    title          = "{Study of the spin and parity of the Higgs boson in diboson decays with the ATLAS detector}",
    journal        = "Eur. Phys. J. C",
    volume         = "75",
    year           = "2015",
    pages          = "476",
    doi            = "10.1140/epjc/s10052-015-3685-1",
    reportNumber   = "CERN-PH-EP-2015-114",
    eprint         = "1506.05669",
    archivePrefix  = "arXiv",
    primaryClass   = "hep-ex",
    related        = "HIGG-2013-17-err",
    relatedstring  = "Erratum:",
}

@Article{HIGG-2014-04,
    author         = "{ATLAS Collaboration}",
    title          = "{Search for Scalar Diphoton Resonances in the Mass Range 65--600\,GeV with the ATLAS Detector in \(pp\) Collision Data at \(\sqrt{s} = 8\,\text{TeV}\)}",
    journal        = "Phys. Rev. Lett.",
    volume         = "113",
    year           = "2014",
    pages          = "171801",
    doi            = "10.1103/PhysRevLett.113.171801",
    reportNumber   = "CERN-PH-EP-2014-142",
    eprint         = "1407.6583",
    archivePrefix  = "arXiv",
    primaryClass   = "hep-ex",
}

@Article{HIGG-2014-14,
    author         = "{ATLAS and CMS Collaborations}",
    title          = "{Combined Measurement of the Higgs Boson Mass in \(pp\) Collisions at \(\sqrt{s} = 7\) and \(8\,\text{TeV}\) with the ATLAS and CMS Experiments}",
    journal        = "Phys. Rev. Lett.",
    volume         = "114",
    year           = "2015",
    pages          = "191803",
    doi            = "10.1103/PhysRevLett.114.191803",
    reportNumber   = "CERN-PH-EP-2015-075",
    eprint         = "1503.07589",
    archivePrefix  = "arXiv",
    primaryClass   = "hep-ex",
}

@Article{PERF-2014-03,
    author         = "{ATLAS Collaboration}",
    title          = "{Performance of pile-up mitigation techniques for jets in \(pp\) collisions at \(\sqrt{s} = 8\,\text{TeV}\) using the ATLAS detector}",
    journal        = "Eur. Phys. J. C",
    volume         = "76",
    year           = "2016",
    pages          = "581",
    doi            = "10.1140/epjc/s10052-016-4395-z",
    reportNumber   = "CERN-PH-EP-2015-206",
    eprint         = "1510.03823",
    archivePrefix  = "arXiv",
    primaryClass   = "hep-ex",
}

@Article{HIGG-2015-07,
    author         = "{ATLAS and CMS Collaborations}",
    title          = "{Measurements of the Higgs boson production and decay rates and constraints on its couplings from a combined ATLAS and CMS analysis of the LHC \(pp\) collision data at \(\sqrt{s} = 7\) and \(8\,\text{TeV}\)}",
    journal        = "JHEP",
    volume         = "08",
    year           = "2016",
    pages          = "045",
    doi            = "10.1007/JHEP08(2016)045",
    reportNumber   = "CERN-EP-2016-100",
    eprint         = "1606.02266",
    archivePrefix  = "arXiv",
    primaryClass   = "hep-ex",
}

@Article{PERF-2015-09,
    author         = "{ATLAS Collaboration}",
    title          = "{Jet reconstruction and performance using particle flow with the ATLAS Detector}",
    journal        = "Eur. Phys. J. C",
    volume         = "77",
    year           = "2017",
    pages          = "466",
    doi            = "10.1140/epjc/s10052-017-5031-2",
    reportNumber   = "CERN-EP-2017-024",
    eprint         = "1703.10485",
    archivePrefix  = "arXiv",
    primaryClass   = "hep-ex",
}

@Article{STDM-2016-04,
    author         = "{ATLAS Collaboration}",
    title          = "{Measurement of the Drell--Yan triple-differential cross section in \(pp\) collisions at \(\sqrt{s} = 8\,\text{TeV}\)}",
    journal        = "JHEP",
    volume         = "12",
    year           = "2017",
    pages          = "059",
    doi            = "10.1007/JHEP12(2017)059",
    reportNumber   = "CERN-EP-2017-152",
    eprint         = "1710.05167",
    archivePrefix  = "arXiv",
    primaryClass   = "hep-ex",
}

@Article{DAPR-2018-01,
    author         = "{ATLAS Collaboration}",
    title          = "{ATLAS data quality operations and performance for 2015--2018 data-taking}",
    journal        = "JINST",
    volume         = "15",
    year           = "2020",
    pages          = "P04003",
    doi            = "10.1088/1748-0221/15/04/P04003",
    reportNumber   = "CERN-EP-2019-207",
    eprint         = "1911.04632",
    archivePrefix  = "arXiv",
    primaryClass   = "physics.ins-det",
}

@Article{HIGG-2018-04,
    author         = "{ATLAS Collaboration}",
    title          = "{Observation of \(H \rightarrow b\bar{b}\) decays and \(VH\) production with the ATLAS detector}",
    journal        = "Phys. Lett. B",
    volume         = "786",
    year           = "2018",
    pages          = "59",
    doi            = "10.1016/j.physletb.2018.09.013",
    reportNumber   = "CERN-EP-2018-215",
    eprint         = "1808.08238",
    archivePrefix  = "arXiv",
    primaryClass   = "hep-ex",
}

@Article{HIGG-2018-13,
    author         = "{ATLAS Collaboration}",
    title          = "{Observation of Higgs boson production in association with a top quark pair at the LHC with the ATLAS detector}",
    journal        = "Phys. Lett. B",
    volume         = "784",
    year           = "2018",
    pages          = "173",
    doi            = "10.1016/j.physletb.2018.07.035",
    reportNumber   = "CERN-EP-2018-138",
    eprint         = "1806.00425",
    archivePrefix  = "arXiv",
    primaryClass   = "hep-ex",
}

@Article{MUON-2018-03,
    author         = "{ATLAS Collaboration}",
    title          = "{Muon reconstruction and identification efficiency in ATLAS using the full Run~2 \(pp\) collision data set at \(\sqrt{s} = 13\,\text{TeV}\)}",
    journal        = "Eur. Phys. J. C",
    volume         = "81",
    year           = "2021",
    pages          = "578",
    doi            = "10.1140/epjc/s10052-021-09233-2",
    reportNumber   = "CERN-EP-2020-199",
    eprint         = "2012.00578",
    archivePrefix  = "arXiv",
    primaryClass   = "hep-ex",
}

@Article{EGAM-2019-01,
    author         = "{ATLAS Collaboration}",
    title          = "{Tools for estimating fake/non-prompt lepton backgrounds with the ATLAS detector at the LHC}",
    journal        = "JINST",
    volume         = "18",
    year           = "2023",
    pages          = "T11004",
    doi            = "10.1088/1748-0221/18/11/T11004",
    reportNumber   = "CERN-EP-2022-214",
    eprint         = "2211.16178",
    archivePrefix  = "arXiv",
    primaryClass   = "hep-ex",
}

@Article{GENR-2019-02,
    author         = "{ATLAS Collaboration}",
    title          = "{The ATLAS experiment at the CERN Large Hadron Collider: a description of the detector configuration for Run~3}",
    journal        = "JINST",
    volume         = "19",
    year           = "2024",
    pages          = "P05063",
    doi            = "10.1088/1748-0221/19/05/P05063",
    reportNumber   = "CERN-EP-2022-259",
    eprint         = "2305.16623",
    archivePrefix  = "arXiv",
    primaryClass   = "physics.ins-det",
}

@Article{HIGG-2019-14,
    author         = "{ATLAS Collaboration}",
    title          = "{A search for the dimuon decay of the Standard Model Higgs boson with the ATLAS detector}",
    journal        = "Phys. Lett. B",
    volume         = "812",
    year           = "2021",
    pages          = "135980",
    doi            = "10.1016/j.physletb.2020.135980",
    reportNumber   = "CERN-EP-2020-117",
    eprint         = "2007.07830",
    archivePrefix  = "arXiv",
    primaryClass   = "hep-ex",
}

@Article{HIGG-2019-16,
    author         = "{ATLAS Collaboration}",
    title          = "{Measurement of the Higgs boson mass with \(H \rightarrow \gamma\gamma\) decays in \(140\,\text{fb}^{-1}\) of \(\sqrt{s} = 13\,\text{TeV}\) \(pp\) collisions with the ATLAS detector}",
    journal        = "Phys. Lett. B",
    volume         = "847",
    year           = "2023",
    pages          = "138315",
    doi            = "10.1016/j.physletb.2023.138315",
    reportNumber   = "CERN-EP-2023-160",
    eprint         = "2308.07216",
    archivePrefix  = "arXiv",
    primaryClass   = "hep-ex",
}

@Article{JETM-2020-03,
    author         = "{ATLAS Collaboration}",
    title          = "{The performance of missing transverse momentum reconstruction and its significance with the ATLAS detector using \(140\,\text{fb}^{-1}\) of \(\sqrt{s} = 13\,\text{TeV}\) \(pp\) collisions}",
    journal        = "Eur. Phys. J. C",
    volume         = "85",
    year           = "2025",
    pages          = "606",
    doi            = "10.1140/epjc/s10052-025-14062-8",
    reportNumber   = "CERN-EP-2024-023",
    eprint         = "2402.05858",
    archivePrefix  = "arXiv",
    primaryClass   = "hep-ex",
}

@Article{EGAM-2021-01,
    author         = "{ATLAS Collaboration}",
    title          = "{Electron and photon efficiencies in LHC Run~2 with the ATLAS experiment}",
    journal        = "JHEP",
    volume         = "05",
    year           = "2024",
    pages          = "162",
    doi            = "10.1007/JHEP05(2024)162",
    reportNumber   = "CERN-EP-2023-182",
    eprint         = "2308.13362",
    archivePrefix  = "arXiv",
    primaryClass   = "hep-ex",
}

@Article{EGAM-2021-02,
    author         = "{ATLAS Collaboration}",
    title          = "{Electron and photon energy calibration with the ATLAS detector using LHC Run~2 data}",
    journal        = "JINST",
    volume         = "19",
    year           = "2024",
    pages          = "P02009",
    doi            = "10.1088/1748-0221/19/02/P02009",
    reportNumber   = "CERN-EP-2023-128",
    eprint         = "2309.05471",
    archivePrefix  = "arXiv",
    primaryClass   = "hep-ex",
}

@Article{IDTR-2021-01,
    author         = "{ATLAS Collaboration}",
    title          = "{Track and Vertex Reconstruction with the ATLAS Inner Detector}",
    year           = "2026",
    reportNumber   = "CERN-EP-2026-096",
    eprint         = "2605.07585",
    archivePrefix  = "arXiv",
    primaryClass   = "physics.ins-det",
}

@Article{HIGG-2022-20,
    author         = "{ATLAS Collaboration}",
    title          = "{Combined Measurement of the Higgs Boson Mass from the \(H\rightarrow\gamma\gamma\) and \(H\rightarrow ZZ^{*} \rightarrow 4\ell\) Decay Channels with the ATLAS Detector Using \(\sqrt{s} = 7, 8, \text{ and } 13\,\text{TeV}\) \(pp\) Collision Data}",
    journal        = "Phys. Rev. Lett.",
    volume         = "131",
    year           = "2023",
    pages          = "251802",
    doi            = "10.1103/PhysRevLett.131.251802",
    reportNumber   = "CERN-EP-2023-156",
    eprint         = "2308.04775",
    archivePrefix  = "arXiv",
    primaryClass   = "hep-ex",
}

@Article{IDTR-2022-04,
    author         = "{ATLAS Collaboration}",
    title          = "{Software Performance of the ATLAS Track Reconstruction for LHC Run~3}",
    journal        = "Comput. Softw. Big Sci.",
    volume         = "8",
    year           = "2024",
    pages          = "9",
    doi            = "10.1007/s41781-023-00111-y",
    reportNumber   = "CERN-EP-2023-168",
    eprint         = "2308.09471",
    archivePrefix  = "arXiv",
    primaryClass   = "hep-ex",
}

@Article{SOFT-2022-02,
    author         = "{ATLAS Collaboration}",
    title          = "{Software and computing for Run~3 of the ATLAS experiment at the LHC}",
    journal        = "Eur. Phys. J. C",
    volume         = "85",
    year           = "2025",
    pages          = "234",
    doi            = "10.1140/epjc/s10052-024-13701-w",
    reportNumber   = "CERN-EP-2024-100",
    eprint         = "2404.06335",
    archivePrefix  = "arXiv",
    primaryClass   = "hep-ex",
    related        = "SOFT-2022-02-err",
    relatedstring  = "Erratum:",
}

@Article{TRIG-2022-01,
    author         = "{ATLAS Collaboration}",
    title          = "{The ATLAS trigger system for LHC Run~3 and trigger performance in 2022}",
    journal        = "JINST",
    volume         = "19",
    year           = "2024",
    pages          = "P06029",
    doi            = "10.1088/1748-0221/19/06/P06029",
    reportNumber   = "CERN-EP-2023-299",
    eprint         = "2401.06630",
    archivePrefix  = "arXiv",
    primaryClass   = "hep-ex",
}

@Article{FTAG-2023-05,
    author         = "{ATLAS Collaboration}",
    title          = "{Transforming jet flavour tagging at ATLAS}",
    journal        = "Nature Commun.",
    volume         = "17",
    year           = "2026",
    pages          = "541",
    doi            = "10.1038/s41467-025-65059-6",
    reportNumber   = "CERN-EP-2025-103",
    eprint         = "2505.19689",
    archivePrefix  = "arXiv",
    primaryClass   = "hep-ex",
}

@Article{HIGP-2024-11,
    author         = "{ATLAS Collaboration}",
    title          = "{Evidence for the Dimuon Decay of the Higgs Boson in \(pp\) Collisions with the ATLAS Detector}",
    journal        = "Phys. Rev. Lett.",
    volume         = "135",
    year           = "2025",
    pages          = "231802",
    doi            = "10.1103/gzdh-p159",
    reportNumber   = "CERN-EP-2025-149",
    eprint         = "2507.03595",
    archivePrefix  = "arXiv",
    primaryClass   = "hep-ex",
}

@Booklet{ATL-SOFT-PUB-2026-001,
    author         = "{ATLAS Collaboration}",
    title          = "{ATLAS Computing Acknowledgements}",
    howpublished   = "{ATL-SOFT-PUB-2026-001}",
    url            = "https://cds.cern.ch/record/2952666",
    year           = "2026",
}

@Article{LUCID2,
    author         = "Avoni, G. and others",
    title          = "{The new LUCID-2 detector for luminosity measurement and monitoring in ATLAS}",
    journal        = "JINST",
    volume         = "13",
    year           = "2018",
    pages          = "P07017",
    doi            = "10.1088/1748-0221/13/07/P07017",
}

@Article{CMS-HIG-12-028,
    author         = "{CMS Collaboration}",
    title          = "{Observation of a new boson at a mass of 125 GeV with the CMS experiment at the LHC}",
    journal        = "Phys. Lett. B",
    volume         = "716",
    year           = "2012",
    pages          = "30",
    doi            = "10.1016/j.physletb.2012.08.021",
    reportNumber   = "CERN-PH-EP-2012-220",
    eprint         = "1207.7235",
    archivePrefix  = "arXiv",
    primaryClass   = "hep-ex",
}

@Article{CMS-HIG-14-018,
    author         = "{CMS Collaboration}",
    title          = "{Constraints on the spin-parity and anomalous HVV couplings of the Higgs boson in proton collisions at \(7\) and \(8\,\text{TeV}\)}",
    journal        = "Phys. Rev. D",
    volume         = "92",
    year           = "2015",
    pages          = "012004",
    doi            = "10.1103/PhysRevD.92.012004",
    reportNumber   = "CERN-PH-EP-2014-265",
    eprint         = "1411.3441",
    archivePrefix  = "arXiv",
    primaryClass   = "hep-ex",
}

@Article{CMS-HIG-17-035,
    author         = "{CMS Collaboration}",
    title          = "{Observation of \(t\bar{t}H\) Production}",
    journal        = "Phys. Rev. Lett.",
    volume         = "120",
    year           = "2018",
    pages          = "231801",
    doi            = "10.1103/PhysRevLett.120.231801",
    reportNumber   = "CERN-EP-2018-064",
    eprint         = "1804.02610",
    archivePrefix  = "arXiv",
    primaryClass   = "hep-ex",
}

@Article{CMS-HIG-18-016,
    author         = "{CMS Collaboration}",
    title          = "{Observation of Higgs Boson Decay to Bottom Quarks}",
    journal        = "Phys. Rev. Lett.",
    volume         = "121",
    year           = "2018",
    pages          = "121801",
    doi            = "10.1103/PhysRevLett.121.121801",
    reportNumber   = "CERN-EP-2018-223",
    eprint         = "1808.08242",
    archivePrefix  = "arXiv",
    primaryClass   = "hep-ex",
}

@Article{CMS-HIG-19-006,
    author         = "{CMS Collaboration}",
    title          = "{Evidence for Higgs boson decay to a pair of muons}",
    journal        = "JHEP",
    volume         = "01",
    year           = "2021",
    pages          = "148",
    doi            = "10.1007/JHEP01(2021)148",
    reportNumber   = "CERN-EP-2020-164",
    eprint         = "2009.04363",
    archivePrefix  = "arXiv",
    primaryClass   = "hep-ex",
}

@Article{CMS-HIG-24-007,
    author         = "{CMS Collaboration}",
    title          = "{A measurement of the Higgs boson mass in the diphoton decay channel in proton--proton collisions at \(\sqrt{s} = 13\,\text{TeV}\)}",
    year           = "2026",
    reportNumber   = "CERN-EP-2026-195",
    eprint         = "2607.28396",
    archivePrefix  = "arXiv",
    primaryClass   = "hep-ex",
}

@Booklet{ATL-PHYS-PUB-2014-021,
    author         = "{ATLAS Collaboration}",
    title          = "{ATLAS Pythia~8 tunes to \(7\,\text{TeV}\) data}",
    howpublished   = "{ATL-PHYS-PUB-2014-021}",
    url            = "https://cds.cern.ch/record/1966419",
    year           = "2014",
}

@Booklet{ATL-PHYS-PUB-2016-017,
    author         = "{ATLAS Collaboration}",
    title          = "{The Pythia~8 A3 tune description of ATLAS minimum bias and inelastic measurements incorporating the Donnachie--Landshoff diffractive model}",
    howpublished   = "{ATL-PHYS-PUB-2016-017}",
    url            = "https://cds.cern.ch/record/2206965",
    year           = "2016",
}

@Booklet{ATL-PHYS-PUB-2019-026,
    author         = "{ATLAS Collaboration}",
    title          = "{Forward jet vertex tagging using the particle flow algorithm}",
    howpublished   = "{ATL-PHYS-PUB-2019-026}",
    url            = "https://cds.cern.ch/record/2683100",
    year           = "2019",
}

@Booklet{ATL-DAPR-PUB-2021-001,
    author         = "{ATLAS Collaboration}",
    title          = "{Luminosity monitoring using \(Z\rightarrow{\ell^+\ell^-}\) events at \(\sqrt{s} = 13\,\text{TeV}\) with the ATLAS detector}",
    howpublished   = "{ATL-DAPR-PUB-2021-001}",
    url            = "https://cds.cern.ch/record/2752951",
    year           = "2021",
}

@Booklet{ATL-DAPR-PUB-2025-001,
    author         = "{ATLAS Collaboration}",
    title          = "{Preliminary luminosity calibration of the ATLAS \(13.6\,\text{TeV}\) data recorded in 2024 and combination with the 2022 and 2023 measurements}",
    howpublished   = "{ATL-DAPR-PUB-2025-001}",
    url            = "https://cds.cern.ch/record/2948582",
    year           = "2025",
}
\clearpage
 
\begin{flushleft}
\hypersetup{urlcolor=black}
{\Large The ATLAS Collaboration}

\bigskip

\AtlasOrcid[0000-0002-6665-4934]{G.~Aad}$^\textrm{\scriptsize 102}$,
\AtlasOrcid[0000-0001-7616-1554]{E.~Aakvaag}$^\textrm{\scriptsize 18}$,
\AtlasOrcid[0000-0002-5888-2734]{B.~Abbott}$^\textrm{\scriptsize 121}$,
\AtlasOrcid[0000-0002-0287-5869]{S.~Abdelhameed}$^\textrm{\scriptsize 83b}$,
\AtlasOrcid[0000-0002-1002-1652]{K.~Abeling}$^\textrm{\scriptsize 54}$,
\AtlasOrcid[0000-0001-5763-2760]{N.J.~Abicht}$^\textrm{\scriptsize 48}$,
\AtlasOrcid[0000-0002-8496-9294]{S.H.~Abidi}$^\textrm{\scriptsize 30}$,
\AtlasOrcid[0009-0003-6578-220X]{M.~Aboelela}$^\textrm{\scriptsize 44}$,
\AtlasOrcid[0000-0002-9987-2292]{A.~Aboulhorma}$^\textrm{\scriptsize 36e}$,
\AtlasOrcid[0000-0001-5329-6640]{H.~Abramowicz}$^\textrm{\scriptsize 154}$
% ...
\bigskip
\\

% ...
$^{18}$Department for Physics and Technology, University of Bergen, Bergen; Norway.\\
% ...
$^{30}$Physics Department, Brookhaven National Laboratory, Upton NY; United States of America.\\
% ...
$^{36}$$^{(a)}$Facult\'e des Sciences Ain Chock, Universit\'e Hassan II de Casablanca;$^{(b)}$Facult\'{e} des Sciences, Universit\'{e} Ibn-Tofail, K\'{e}nitra;$^{(c)}$Facult\'e des Sciences Semlalia, Universit\'e Cadi Ayyad, LPHEA-Marrakech;$^{(d)}$LPMR, Facult\'e des Sciences, Universit\'e Mohamed Premier, Oujda;$^{(e)}$Facult\'e des sciences, Universit\'e Mohammed V, Rabat;$^{(f)}$Institute of Applied Physics, Mohammed VI Polytechnic University, Ben Guerir; Morocco.\\
% ...
$^{44}$Physics Department, Southern Methodist University, Dallas TX; United States of America.\\
% ...
$^{48}$Fakult\"{a}t Physik, Technische Universit{\"a}t Dortmund, Dortmund; Germany.\\
% ...
$^{54}$II. Physikalisches Institut, Georg-August-Universit\"{a}t G\"ottingen, G\"ottingen; Germany.\\
% ...
$^{83}$$^{(a)}$Khalifa University of Science and Technology, Abu Dhabi;$^{(b)}$New York University Abu Dhabi, Abu Dhabi;$^{(c)}$United Arab Emirates University, Al Ain;$^{(d)}$University of Sharjah, Sharjah; United Arab Emirates.\\
% ...
$^{102}$CPPM, Aix-Marseille Universit\'e, CNRS/IN2P3, Marseille; France.\\
% ...
$^{121}$Homer L. Dodge Department of Physics and Astronomy, University of Oklahoma, Norman OK; United States of America.\\
% ...
$^{154}$Raymond and Beverly Sackler School of Physics and Astronomy, Tel Aviv University, Tel Aviv; Israel.\\
% ...
$^{a}$ Also at Affiliated with an institute formerly covered by a cooperation agreement with CERN.\\
$^{b}$ Also at An-Najah National University, Nablus; Palestine.\\
$^{c}$ Also at Borough of Manhattan Community College, City University of New York, New York NY; United States of America.\\
$^{d}$ Also at Center for Interdisciplinary Research and Innovation (CIRI-AUTH), Thessaloniki; Greece.\\
$^{e}$ Also at Centre of Physics of the Universities of Minho and Porto (CF-UM-UP); Portugal.\\
$^{f}$ Also at CERN, Geneva; Switzerland.\\
% ...
$^{*}$ Deceased

\end{flushleft}


%

%
%

%

%
%
%
%

\end{document}